\pdfoutput=1
\documentclass[letterpaper,11pt]{article}
\usepackage[utf8]{inputenc}
\usepackage[letterpaper,top=2cm,bottom=2cm,left=2cm,right=2cm]{geometry}
\usepackage{setspace}
\usepackage{authblk}
\usepackage{amsmath}
\usepackage{amsfonts}
\usepackage{graphicx}
\usepackage{float}
\usepackage{needspace}
\usepackage[numbers,sort&compress,round]{natbib}

\usepackage{caption}
\usepackage[hidelinks]{hyperref}
\usepackage{newtxtext,newtxmath}
\DeclareRobustCommand{\%}{{\fontfamily{ptm}\selectfont\char37}}

\makeatletter
\renewcommand*\l@subsection{\@dottedtocline{2}{1.5em}{3em}}
\makeatother

\begin{document}
\title{\textbf{Tenure and Invention}}

\date{}

\author[1,2,3,4]{Yifan Qian}
\author[1,2,3,4]{Giorgio Tripodi}
\author[1,2,3,4,5,*]{Dashun Wang}
\affil[1]{Center for Science of Science and Innovation, Northwestern University, Evanston, IL, USA}
\affil[2]{Ryan Institute on Complexity, Northwestern University, Evanston, IL, USA}
\affil[3]{Northwestern Innovation Institute, Northwestern University, Evanston, IL, USA}
\affil[4]{Kellogg School of Management, Northwestern University, Evanston, IL, USA}
\affil[5]{McCormick School of Engineering, Northwestern University, Evanston, IL, USA}
\affil[*]{Correspondence to: \href{mailto:dashun.wang@kellogg.northwestern.edu}{dashun.wang@kellogg.northwestern.edu}}

\maketitle

\section*{Abstract}

Tenure is a defining institution in science, shaping both the production of scientific knowledge and its translation into practical applications. A widely held view is that the pursuit of tenure discourages academic invention, motivating efforts to incorporate innovation and entrepreneurship into tenure criteria across US universities. Yet systematic assessments of this view have been limited by the difficulty of tracing both the timing of tenure and the timing of invention. Here we integrate confidential invention disclosure and patent records from 15 US research universities with longitudinal career data on over 14,000 faculty. Consistent with the prevailing view, we find that the annual share of faculty receiving granted patents increases more than sixfold in the years surrounding tenure. Strikingly, however, when we measure inventive activity by the timing of invention disclosures rather than granted patents, this increase disappears, revealing remarkably stable rates of inventive activity before and after tenure. Indeed, tracing individual patents back to their original invention disclosures, we find that 92\% of patents granted in the tenure year or the three subsequent years in fact originate from inventions disclosed before tenure. Further, by linking individual invention disclosures to their subsequent licensing outcomes, we find that inventions disclosed before tenure are just as likely to be licensed as those disclosed afterward, suggesting that pre-tenure inventions are no less commercially consequential. The stability of inventive activity around tenure persists when accounting for changes in scientific productivity and differences in the estimated commercial potential of research. Overall, our findings challenge conventional wisdom about when scientists invent and how academic institutions shape inventive activity, with implications for scientific careers, the design of academic incentives, and the societal returns to science.

\newpage
\section*{Introduction}

Tenure represents a critical juncture in a scientific career, sharply conditioning the rate, direction, and impact of scientific research~\cite{carter2021innovation,tripodi2025tenure}. As a distinctive form of labor contract, tenure plays a central role in shaping the incentives of scientists and science institutions, and, collectively, the nature of research output~\cite{tripodi2025tenure,brogaard2018economists}. At the same time, research universities are responsible for producing much of the world's fundamental knowledge and underpin many of its most consequential technological advances~\cite{yin2022public,ding2006gender,ahmadpoor2017dual,owensmith2018research,powell1998universities,arora2026edison,daniels2026johns}. Understanding how tenure shapes the pursuit of research with practical applications is thus important not only for the scientific community and the design of academic incentives but also for the broader public, given the role of public investments in supporting university research and the role of academic inventions in advancing human progress~\cite{bush1945science,lane2009assessing,zolas2015wrapping,gross2026wwii,azoulay2025nih,li2017applied,fleming2019government,qian2026rise,wang2025funding,azoulay2011incentives}.

A widely held view is that faculty engage substantially less in inventive activities before tenure than after~\cite{carter2021innovation,sanberg2014changing,stevens2011role}. The tenure system creates powerful incentives for junior faculty to produce high-impact publications within a fixed probationary period, potentially at the expense of pursuing inventions and their commercial applications~\cite{tripodi2025tenure,scharfmann2025pasteurs}. Indeed, empirical studies have documented substantial gaps in patenting activity between junior and senior faculty~\cite{azoulay2007determinants,allen2007entrepreneurship}. These considerations have motivated a series of debates and reforms over the past decades, advocating the inclusion of invention, commercialization, and entrepreneurship in promotion and tenure criteria, with such reforms adopted across a range of US universities~\cite{carter2021innovation,sanberg2014changing,stevens2011role}. These debates are particularly timely, as advances at the scientific frontier, from artificial intelligence to biotechnology and clean energy, increasingly present opportunities to address major societal challenges~\cite{shao2025sciscigpt,lane2024track}. Whether the incentives governing scientific careers impede the pursuit of such opportunities is a central question for science and innovation policy.

Despite the prominence of these debates, our empirical understanding of the relationship between tenure and invention has been limited by two key measurement challenges. First, the timing of tenure has been difficult to establish systematically across individual careers. Existing evidence leaves open the question of how inventive activity evolves around tenure itself, as this evidence is largely based on career-age profiles and comparisons across academic ranks~\cite{jones2010age,jones2011age,azoulay2007determinants,ding2006gender,allen2007entrepreneurship,bercovitz2008academic,thursby2007patterns,thursby2011faculty}. Second, granted patents, a conventional measure of inventive output, typically lag the inventive activity they capture by several years. Such delays may be particularly consequential around tenure, given that scientific productivity increases sharply during the tenure track, typically peaking just before tenure~\cite{tripodi2025tenure}. Invention disclosures, by contrast, capture when researchers first formally pursue the commercial potential of their discoveries~\cite{bercovitz2008academic,owensmith2001patent}. Yet these records are confidential and dispersed across individual institutions.

Here we bring together two complementary sources of data that allow us to address these measurement challenges simultaneously. To systematically examine university innovation, we developed Bridge~\cite{wang2024i}, a multi-institutional research collaboration network through which we collect and harmonize confidential administrative records of invention disclosures, patents, and licensing agreements directly from the Technology Transfer Offices (TTOs) of 15 US research universities, spanning 13 states and collectively accounting for approximately 14\% of US academic R\&D expenditures (SM section~\ref{si:bridge}). We link these records to longitudinal faculty rosters from the Academic Analytics Research Center (AARC), covering 14,159 scientists and engineers between 2011 and 2020 (SM section~\ref{si:datasets}). This integration allows us to observe faculty regardless of whether they engage in inventive activity and to trace both invention disclosures and granted patents for 2,103 individual faculty members in the years before and after tenure.

\section*{Tenure and patenting}

We begin by examining the relationship between academic seniority and patenting, a conventional measure of inventive output. For each year between 2011 and 2020, we measure the share of junior faculty (assistant professors) and senior faculty (associate and full professors) receiving at least one US patent~(SM section~\ref{si:sample}). We find a pronounced and persistent gap in patenting activity between junior and senior faculty (Fig.~\ref{fig:Figure1}a). Across the ten years, senior faculty are 4.9 times as likely as junior faculty to receive a patent in a given year. A similar gap emerges when examining the number of patents granted per faculty member (Fig.~\ref{fig:Figure1}b). These patterns persist when accounting for institutional, disciplinary, and calendar-year differences (SM sections~\ref{si:regressions}-\ref{si:logit} and Figs.~\ref{fig:S_regression_linear_fig1}-\ref{fig:S_regression_fig1}).

To further unpack these differences within individual careers, we examine how patenting activity evolves around tenure itself by following the patenting trajectories of 2,103 faculty members who received tenure between 2012 and 2020 (SM section~\ref{si:sample}), aligning their careers by their tenure years. We find that the share of faculty receiving granted patents increases sharply around tenure, rising from 1.0\% three years before tenure to 6.7\% three years after tenure (Fig.~\ref{fig:Figure1}c), representing a more than sixfold increase over this period. The number of patents granted per faculty member exhibits a similar trajectory (Fig.~\ref{fig:Figure1}d). These patterns are robust across tenure cohorts, alternative samples, broad areas of research, alternative sources of patent data, and regression specifications incorporating faculty fixed effects (SM sections~\ref{si:regressions}-\ref{si:areas} and Figs.~\ref{fig:S_regression_linear_fig1}-\ref{fig:S_areas_patents}).

Taken together, the sheer magnitude of these differences lends seemingly compelling empirical support to the prevailing view that the pursuit of tenure comes at the expense of academic invention. Yet as we show next, a strikingly different picture emerges when we examine the timing of invention disclosures rather than granted patents.

\section*{Tenure and invention}

Central to the policy debate surrounding tenure and invention, however, is the timing of inventive activity itself. While granted patents capture the outcomes of such activity, they provide an indirect and substantially delayed measure of when it occurs. Here our dataset allows us to examine invention disclosures, which capture when faculty first formally pursue the commercial potential of their discoveries. Following the same 2,103 faculty members through the tenure transition, we find that the share of faculty filing invention disclosures remains remarkably stable throughout the seven-year window (Fig.~\ref{fig:Figure2}a). In any given year, approximately one in seven faculty members files at least one invention disclosure, irrespective of tenure status. We observe a similarly stable trajectory when examining the number of invention disclosures per faculty member (Fig.~\ref{fig:Figure2}b). These patterns are robust across tenure cohorts, alternative samples, broad areas of research, and regression specifications incorporating faculty fixed effects (SM sections~\ref{si:regressions}-\ref{si:logit}, \ref{si:cohorts}-\ref{si:areas}, and Figs.~\ref{fig:S_disclosures_cohort}-\ref{fig:S_regression_fig2}).

How do we reconcile these sharply contrasting dynamics of patenting and inventive activity? A distinctive feature of the Bridge data is that the administrative records link individual patents to their underlying invention disclosures, allowing us to trace each granted patent back to the timing of its original disclosure. Strikingly, among patents granted in the tenure year or the three subsequent years, 92.1\% originate from inventions disclosed before tenure, with 52.5\% disclosed in the three years preceding tenure and a further 39.6\% disclosed even earlier (Fig.~\ref{fig:Figure2}c and SM Fig.~\ref{fig:S_areas_disclosures}c). Indeed, for these patents, the median time separating an invention disclosure from a granted patent is five years (SM section~\ref{si:origin}).

To further unpack the origins of this disparity, we examine patent applications, which occupy an intermediate stage between invention disclosures and granted patents. The pronounced increase in patenting activity around tenure becomes substantially smaller when patent applications are dated by their filing year and virtually disappears when the first patent application for each invention is dated by its priority year (SM section~\ref{si:applications} and Figs.~\ref{fig:S_application_measures}a-c and~\ref{fig:S_samples_applications}). Yet even patent applications capture only a subset of inventive activity: fewer than half of invention disclosures lead to a US non-provisional patent application within four years (SM section~\ref{si:applications} and Fig.~\ref{fig:S_application_measures}d). Interestingly, among the 1,365 faculty who received tenure between 2012 and 2017, for whom every disclosure can be followed for four years, this fraction remains relatively stable around tenure, at 43.3\% before tenure and 40.7\% from the tenure year onward (SM Fig.~\ref{fig:S_application_measures}d). Similarly, we find for these faculty no discernible increase in the probability that an invention disclosure leads to a granted patent, with four-year conversion rates of 12.4\% before tenure and 10.5\% from the tenure year onward (Fig.~\ref{fig:Figure2}d, SM section~\ref{si:licensing}, and Figs.~\ref{fig:S_areas_disclosures}-\ref{fig:S_regression_fig2}). Thus, the pronounced disparity in patenting activity around tenure appears to reflect primarily the timing with which inventions become visible in patent records, rather than differences in either the rate of inventive activity or the likelihood that inventions progress through the patenting process.

\section*{Tenure and the direction of research}

The remarkable stability of inventive activity around tenure is particularly intriguing given the pronounced changes in both the rate and direction of scientific research over the same period~\cite{tripodi2025tenure}. We focus here on the same 1,365 faculty members as in Fig.~\ref{fig:Figure2}d, who received tenure between 2012 and 2017. For this group, the average number of publications per faculty member increases by 36\% in the three years leading up to tenure (SM section~\ref{si:papers} and Fig.~\ref{fig:S_papers}a). One possibility is that the stability of inventive activity masks substantial changes in the composition of scientific output, with the growth in scientific productivity during the tenure track driven disproportionately by research with limited commercial potential.

To explore this possibility, we further integrate publication records from the Dimensions database and develop a machine learning approach to estimate the commercial potential of individual scientific publications~\cite{masclans2025measuring,wang2024innovationinsights,marx2020reliance,marx2021reliance,marx2024patenting} based on their textual content (SM section~\ref{si:potential}). Interestingly, the sharp increase in scientific productivity during the tenure track extends to research with substantial commercial promise. In the three years leading up to tenure, the number of publications with the highest estimated commercial potential increases by 51\%, compared with an increase of 34\% for publications with the lowest estimated commercial potential (SM section~\ref{si:papers} and Fig.~\ref{fig:S_papers}b-c). Further, the share of publications with the highest estimated commercial potential remains relatively stable throughout the years surrounding tenure, at approximately 8\% (SM Fig.~\ref{fig:S_papers}d). Hence, the growth in scientific productivity during the tenure track does not appear to be disproportionately driven by research with limited commercial potential.

Further, regression analyses incorporating faculty fixed effects show that the stability of inventive activity around tenure persists when accounting for both the volume and the estimated commercial potential of scientific output (SM section~\ref{si:controls} and Figs.~\ref{fig:S_regression_controls_linear}-\ref{fig:S_regression_controls}). Taken together, these findings suggest that the pronounced growth in scientific productivity during the tenure track is accompanied neither by an observable shift away from commercially promising research nor by a decline in inventive activity.

\section*{Tenure and commercial outcomes}

The relationship between tenure and invention concerns not only the volume of inventive activity but also its commercial consequences. Indeed, realizing the commercial potential of academic research often requires substantial engagement by faculty beyond the initial act of invention, including further technological development and interactions with industry~\cite{sanberg2014changing,jensen2003disclosure,thursby2003university,wu2015commercialization}. The competing demands on tenure-track faculty, together with differences in their experience and professional networks, may therefore have consequences for the commercial outcomes of their inventions.

Tracing the commercial outcomes of inventions, however, has remained a key challenge, given the confidential nature of university licensing records. Here the Bridge data offer a rare opportunity to examine this question, allowing us to link individual invention disclosures to their subsequent licensing agreements and to situate these inventions within the careers of their inventors. Allowing a common four-year window for licensing to occur, we find for the same 1,365 faculty that 17.1\% of inventions disclosed in the three years preceding tenure are subsequently licensed, compared with 16.8\% of those disclosed from the tenure year onward (difference = $-$0.3 percentage points; 95\% CI: $-$4.7 to 3.8; Fig.~\ref{fig:Figure2}e and SM section~\ref{si:licensing}). This pattern persists when accounting for faculty fixed effects (SM sections~\ref{si:regressions}-\ref{si:logit}, \ref{si:areas}, and Figs.~\ref{fig:S_areas_disclosures}-\ref{fig:S_regression_fig2}). Thus, not only do faculty invent at comparable rates before and after tenure, but the inventions they produce during the tenure track appear to be no less commercially consequential.

\section*{Discussion}

Tenure represents a defining institution in science, with profound implications for the incentives and career trajectories of scientists. Our findings challenge the widely held view that the pursuit of tenure comes at the expense of academic invention. While patenting activity increases substantially around tenure, the vast majority of patents granted shortly after tenure in fact originate from inventions disclosed before tenure. Moreover, the pronounced growth in scientific productivity during the tenure track extends to research with substantial commercial potential, while both the rate of inventive activity and the likelihood of subsequent licensing remain remarkably stable before and after tenure. The presumed tension between science and invention emphasizes the competing demands these activities place on scientists, yet scientific discoveries themselves may also create new opportunities for invention~\cite{azoulay2019public,poege2019science}. The pursuit of scientific publications and the pursuit of their practical applications may thus be less at odds than commonly imagined~\cite{scharfmann2025pasteurs,owensmith2003separate}.

Over the past two decades, efforts to incorporate invention, commercialization, and entrepreneurship into promotion and tenure criteria have been motivated in part by concerns that traditional academic incentives discourage junior faculty from pursuing practical applications~\cite{carter2021innovation,sanberg2014changing,stevens2011role}. Our findings challenge a central empirical premise of this argument. Although our findings do not establish whether changes in tenure criteria would stimulate additional invention, they highlight an important distinction between two policy objectives: incentivizing faculty to invent and recognizing the inventive contributions they already make~\cite{hvide2018university,merton1968matthew}.

Indeed, what has often been viewed as a problem of incentives may, at least in part, be a problem of recognition~\cite{spitzmueller2025resistance,cefa2026addressing}. The median delay between invention disclosure and granted patent is comparable in length to the tenure track itself~\cite{tripodi2025tenure}, highlighting a fundamental mismatch between the timescales of academic evaluation and the formal recognition of invention. Hence, relying on granted patents may systematically overlook much of the inventive activity undertaken during the tenure track. In broadening the criteria for tenure, it is therefore important to consider how inventive contributions are measured~\cite{hicks2015bibliometrics,lim2025regional,lane2010metrics}. Invention disclosures, together with assessments of their technological and commercial promise, may offer a more timely account of these contributions.

While our data from 15 US research universities represent, to our knowledge, the largest collection of linked invention disclosure, patent, and faculty career records assembled to date, expanding the geographic scope of our analyses, particularly to countries with different academic career structures, represents a fruitful area for future research. Further, our findings characterize the dynamics of scientific and inventive activity around tenure and are correlational by nature, without implying any causal effects.

More broadly, research universities occupy a distinctive position in society, serving as both producers of fundamental knowledge and sources of key technological advances. Understanding how the institutions governing scientific careers shape the pursuit of practical applications is increasingly important amid growing demands for universities to demonstrate societal impact~\cite{lane2011measuring}. Our findings suggest that the inventive contributions of junior faculty may be substantially greater than conventional measures have led us to believe, offering a new empirical basis for the design of academic institutions that support both scientific progress and its societal returns.

\clearpage
\section*{Acknowledgments}

We thank Benjamin F. Jones for thoughtful comments. We thank all members of the Center for Science of Science and Innovation at Northwestern University for helpful discussions. This work is supported by the National Science Foundation under Award Number 2404035. The authors used large language models to assist with literature search and coding, and to improve the language, style, and readability of the manuscript. The authors take full responsibility for the accuracy and integrity of the work.

\section*{Author contributions}

Y.Q. and D.W. jointly conceived the project, all authors designed the experiments, Y.Q. collected data, Y.Q. performed empirical analyses with help from G.T., all authors collaboratively interpreted results, Y.Q. and D.W. wrote the manuscript, and all authors edited the manuscript.

\section*{Competing interests}

The authors declare no competing interests.

\clearpage
\section*{Figures}

\begin{figure}[H]
\centering
\includegraphics[width=0.85\columnwidth]{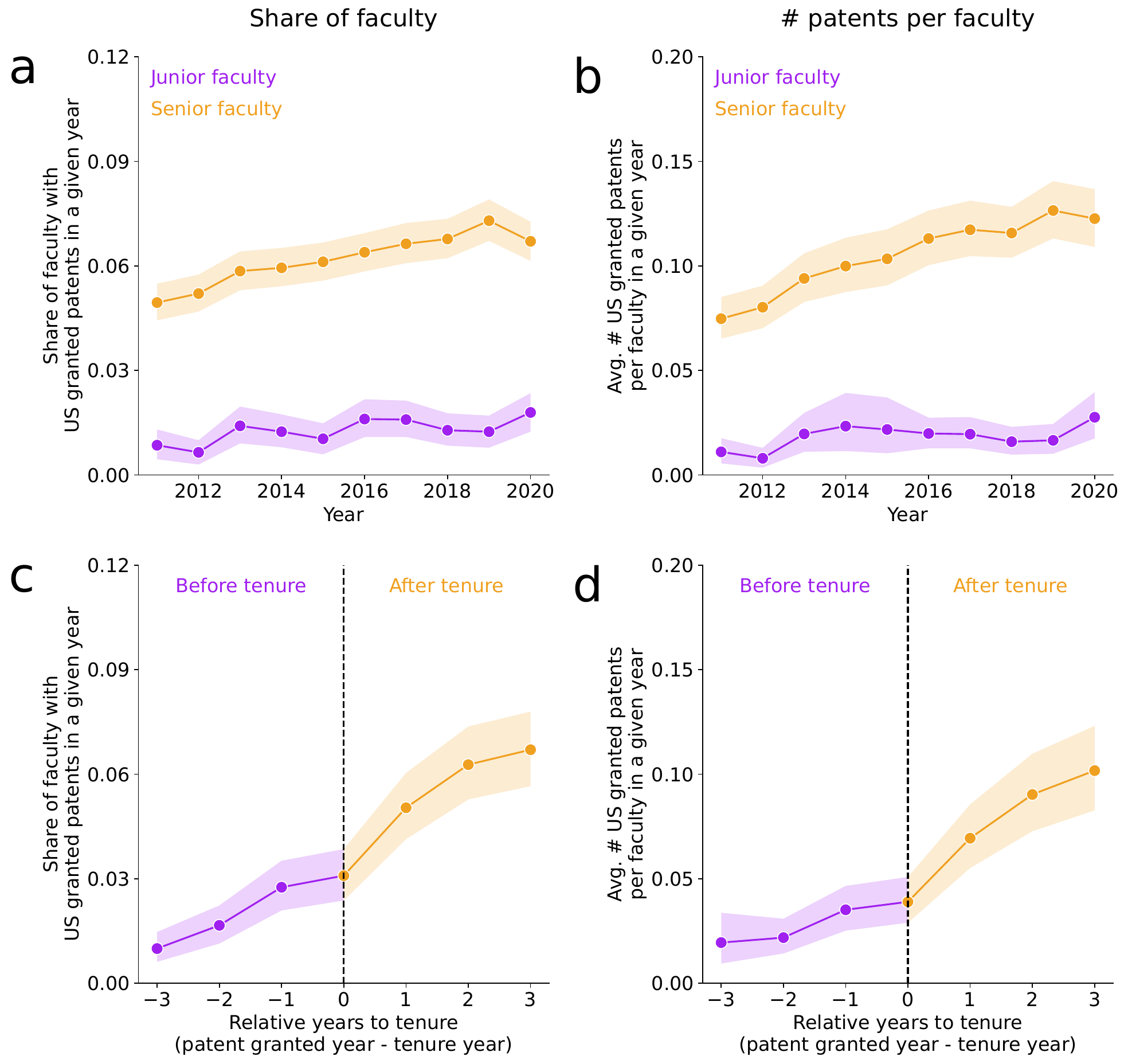}
\caption{\textbf{Tenure and patenting.} (\textbf{a} and \textbf{b}) Share of faculty granted at least one US patent (\textbf{a}) and average number of US patents granted per faculty member (\textbf{b}) in each calendar year from 2011 to 2020, for faculty who were junior (assistant professors) or senior (associate and full professors) in that year. Both panels include the 14,159 tenure-line faculty members in our sample at 15 US universities. (\textbf{c} and \textbf{d}) The same two measures by year relative to tenure, for the 2,103 faculty who received tenure between 2012 and 2020. We use US patents linked to invention disclosures in the records of the universities' Technology Transfer Offices and date them by grant year. In \textbf{c} and \textbf{d}, the dashed line marks the tenure year. Shaded bands show 95\% bootstrap confidence intervals.}
\label{fig:Figure1}
\end{figure}

\clearpage
\begin{figure}[H]
\centering
\includegraphics[width=1.0\columnwidth]{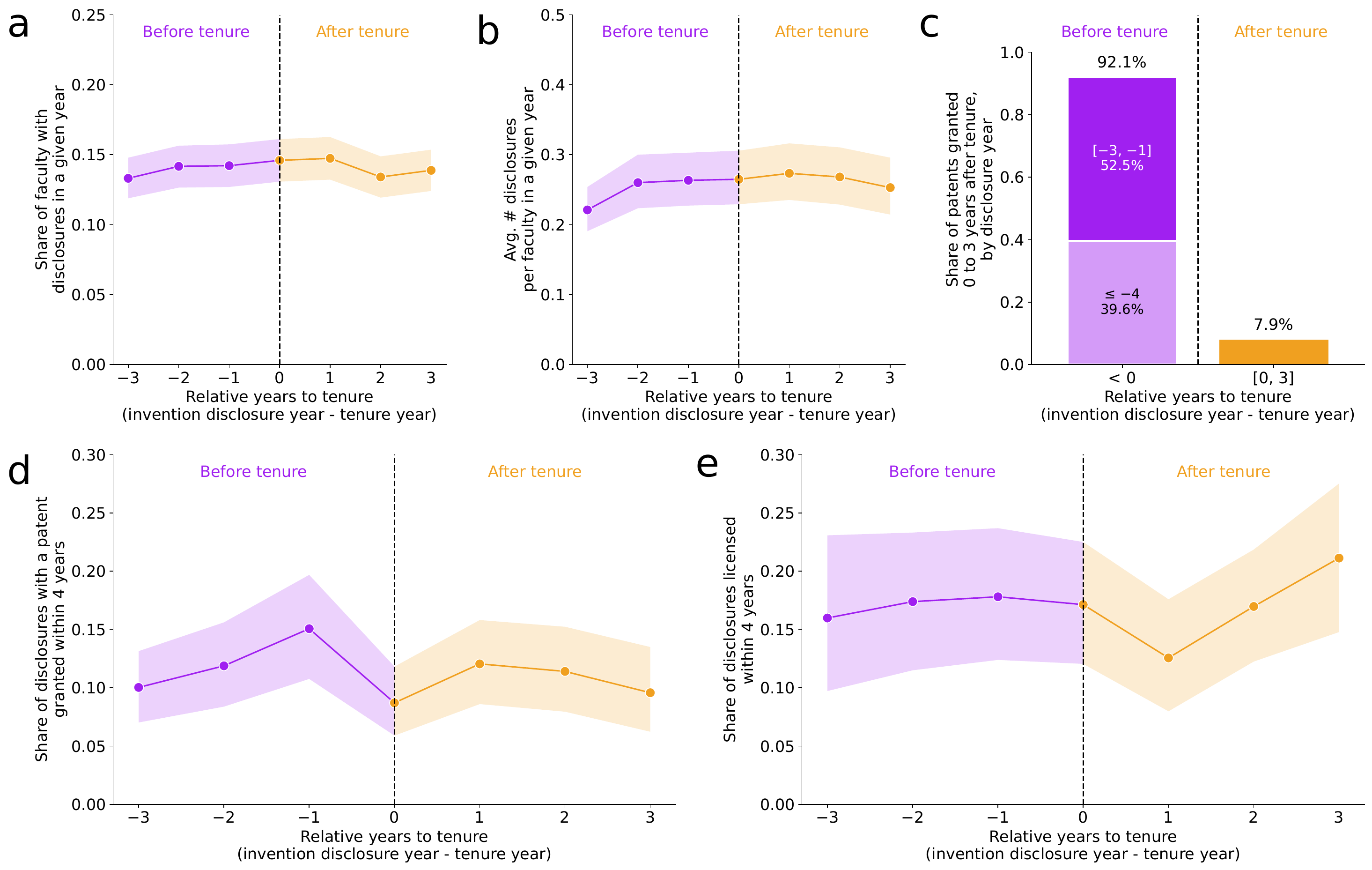}
\caption{\textbf{Tenure and invention.} (\textbf{a} and \textbf{b}) Share of faculty filing at least one invention disclosure (\textbf{a}) and average number of disclosures per faculty member (\textbf{b}), by year relative to tenure. (\textbf{c}) Distribution of faculty-patent pairs for US patents granted in the tenure year or the three subsequent years, by disclosure year relative to tenure. (\textbf{d} and \textbf{e}) Share of disclosures filed in each relative year that led to a granted US patent (\textbf{d}) or a license (\textbf{e}) within four years. Panels \textbf{a} to \textbf{c} follow the 2,103 faculty who received tenure between 2012 and 2020. Panels \textbf{d} and \textbf{e} follow the 1,365 faculty who received tenure between 2012 and 2017. In \textbf{a}-\textbf{b} and \textbf{d}-\textbf{e}, the dashed line marks the tenure year. Shaded bands show 95\% bootstrap confidence intervals.}
\label{fig:Figure2}
\end{figure}

\clearpage
\setcounter{section}{0}\setcounter{figure}{0}\setcounter{equation}{0}
\renewcommand{\theHfigure}{S\arabic{figure}}
\renewcommand{\theHequation}{S\arabic{equation}}

\renewcommand{\thesection}{S\arabic{section}}
\renewcommand{\thefigure}{S\arabic{figure}}
\renewcommand{\theequation}{S\arabic{equation}}
\renewcommand{\refname}{Supplementary References}
\setcounter{tocdepth}{2}

\begin{center}
{\Large\bfseries Supplementary Materials for \\ Tenure and Invention}
\end{center}

\begin{center}
Yifan Qian\textsuperscript{1,2,3,4}, Giorgio Tripodi\textsuperscript{1,2,3,4}, and Dashun Wang\textsuperscript{1,2,3,4,5,*}
\end{center}

\begin{center}\small\singlespacing
\textsuperscript{1}Center for Science of Science and Innovation, Northwestern University, Evanston, IL, USA\\
\textsuperscript{2}Ryan Institute on Complexity, Northwestern University, Evanston, IL, USA\\
\textsuperscript{3}Northwestern Innovation Institute, Northwestern University, Evanston, IL, USA\\
\textsuperscript{4}Kellogg School of Management, Northwestern University, Evanston, IL, USA\\
\textsuperscript{5}McCormick School of Engineering, Northwestern University, Evanston, IL, USA\\
\textsuperscript{*}Correspondence to: \href{mailto:dashun.wang@kellogg.northwestern.edu}{dashun.wang@kellogg.northwestern.edu}
\end{center}

\tableofcontents

\clearpage

\section{Main datasets\label{si:datasets}}

This study draws on four main sources of data, comprising 18 datasets labeled D1 to D18 in these Supplementary Materials (SM). D1 to D15 are the administrative records of the Technology Transfer Offices (TTOs) of 15 US research universities, collected through Bridge (\href{https://niinstitute.kellogg.northwestern.edu/bridge}{https://niinstitute.kellogg.northwestern.edu/bridge})~\cite{SM:wang2024i}. D16 contains faculty rosters from the Academic Analytics Research Center (AARC) (\href{https://www.aarcresearch.org/}{https://www.aarcresearch.org/}), D17 covers publications and patents from the Dimensions database (\href{https://www.dimensions.ai/}{https://www.dimensions.ai/}), and D18 consists of patent-paper pairs from Reliance on Science (\href{https://relianceonscience.org/}{https://relianceonscience.org/}). The records in D1 to D15 are confidential under our data use agreements with the participating universities, and we therefore do not name them. The protocol for collecting these records was reviewed and approved by the Institutional Review Board of Northwestern University (IRB No. STU00222200). Together, these data allow us to follow individual faculty members through the years before and after tenure, track their scientific publications, and observe when their inventions are disclosed, patented, and licensed.

\subsection{Bridge (D1-D15)\label{si:bridge}}

Bridge, hosted at the Northwestern Innovation Institute, is a collaborative initiative that securely links administrative records from participating universities across different stages of the research and innovation process. Over several years, we worked directly with the TTOs of 15 US research universities to collect and harmonize confidential administrative records. These universities span 13 states and together accounted for approximately 14\% of US academic R\&D expenditures in fiscal year 2024, according to the Higher Education Research and Development (HERD) Survey of the National Center for Science and Engineering Statistics. The records of each TTO include invention disclosures, patents, and licenses as well as the links among them.

\subsection{Academic Analytics Research Center (AARC) (D16)\label{si:aarc}}

The Academic Analytics Research Center (AARC) provides annual rosters of tenure-line faculty at more than 300 US universities from 2011 to 2020. For each faculty member, the rosters record the university, academic rank, and fields of research. We focus on two broad areas, (i) life sciences \& medicine and (ii) physical sciences \& engineering, and include all 99 AARC fields within them. Using the research classifications provided by Dimensions, we assign each field to the broad area in which its faculty members in the 2020 AARC roster collectively published the most papers. We identify faculty members listed in any of these fields at any point between 2011 and 2020. For these faculty members, we retain their roster observations at the 15 Bridge universities, including years in which they were listed in other fields. We further require that faculty members are linked to Dimensions (\ref{si:dimensionsdata}) and have published at least one research article with five or more references by 2020. This yields 14,159 faculty members and 93,009 faculty-year observations over the ten-year period.

\subsection{Dimensions (D17)\label{si:dimensionsdata}}

Dimensions is a bibliometric database that links publications, patents, and grants to individual researchers~\cite{SM:herzog2020dimensions}. We use Dimensions researcher IDs to connect the AARC rosters (D16) with the TTO records (D1-D15) in two steps. First, we link faculty members in AARC to Dimensions through their publications, following prior work~\cite{SM:tripodi2025tenure}. Using digital object identifiers (DOIs), we identify in Dimensions the publications that AARC lists for each faculty member. We then match the faculty member to the Dimensions researcher with the largest number of overlapping publications among candidates with matching names and at least three publications in common. Second, we link inventors in the TTO records to Dimensions by name and university. For each inventor, we search among Dimensions researchers affiliated with the same university for those with the same last name and consistent first and middle names, allowing for initials and missing middle names. When several researchers meet these criteria, we choose the one with the closest name match and, if a tie remains, the one with the most papers cited more than three times. The Dimensions researcher ID thus serves as a common identifier, connecting faculty members in D16 to their invention disclosures, patents, and licenses in the TTO records and to their publications and patents in Dimensions.

\subsection{Reliance on Science (RoS) (D18)\label{si:ros}}

Reliance on Science is an openly available dataset that links patents to the scientific papers on which they build~\cite{SM:marx2020reliance,SM:marx2021reliance}. We use its patent-paper pairs, in which a patent and a paper are based on the same scientific idea~\cite{SM:marx2024patenting}. The June 2024 release (version 64) contains approximately 548k such pairs, involving 336k distinct papers and 310k distinct patents. In this study, the pairs serve only to develop and evaluate the machine learning classifier that estimates the commercial potential of a paper (\ref{si:potential}).

\section{Methods, robustness, and sensitivity checks\label{si:methods}}

\subsection{Main faculty sample, tenure year, and observation window\label{si:sample}}

We use the AARC rosters (\ref{si:aarc}) to identify faculty members and determine their career stage in each year. We classify assistant professors as junior (tenure-track) and associate and full professors as senior (tenured). Once faculty members are recorded as senior, we treat them as senior in all later years. Figure~\ref{fig:Figure1}a-b uses all faculty-years, each classified by the faculty member's career stage in that year. We define a faculty member's tenure year as the first year in which they are classified as senior, having been classified as junior in the immediately preceding year. Because the rosters start in 2011, tenure years run from 2012 to 2020. This definition yields 2,103 faculty members, for whom we examine inventive activity over a seven-year window centered on the tenure year. Across these tenure years, the windows span 2009 to 2023. The disclosure and patent records used in our analysis begin with disclosures filed in 2001 and extend into 2024 or later at all 15 Bridge universities, covering the full observation period. An invention disclosure is counted in the calendar year in which it was filed, and a granted patent in the calendar year in which it was granted. We use the US granted patents in the TTO records (\ref{si:bridge}) and attribute each of them to the matched inventors of its originating disclosure. We also examine US non-provisional patent applications, using both filing and priority dates to measure their timing (\ref{si:applications}).

\subsection{Main regression models\label{si:regressions}}

To examine how granted patents and invention disclosures relate to tenure, we estimate one baseline regression for each panel of Figs.~\ref{fig:Figure1} and \ref{fig:Figure2} except Fig.~\ref{fig:Figure2}c. Each baseline specification includes a tenure indicator and a set of fixed effects. We estimate these linear models by ordinary least squares (OLS). As a robustness check, we estimate logit models for binary outcomes and Poisson models for count outcomes (\ref{si:logit}). For the outcomes around tenure, we also estimate models that replace the tenure indicator with six relative-year indicators, using the year before tenure as the reference year. We also apply the linear model with faculty fixed effects to patent applications (\ref{si:applications}).

\textbf{Dependent variables.} We consider six outcome variables, denoted $y_{it}$ for an outcome of faculty member $i$ in year $t$ and $y_{id}$ for disclosure $d$ of faculty member $i$. The outcomes are defined as follows.

\begin{itemize}
\item \textbf{Granted patent}. A binary indicator equal to one if faculty member $i$ was granted at least one US patent in year $t$ and zero otherwise.
\item \textbf{Number of granted patents}. The number of US patents granted to faculty member $i$ in year $t$, a count of zero or more.
\item \textbf{Invention disclosure}. A binary indicator equal to one if faculty member $i$ filed at least one invention disclosure in year $t$ and zero otherwise.
\item \textbf{Number of invention disclosures}. The number of invention disclosures filed by faculty member $i$ in year $t$, a count of zero or more.
\item \textbf{Disclosure patented}. A binary indicator equal to one if a US patent filed on disclosure $d$ was granted within four years and zero otherwise (\ref{si:licensing}).
\item \textbf{Disclosure licensed}. A binary indicator equal to one if disclosure $d$ was licensed within four years and zero otherwise (\ref{si:licensing}).
\end{itemize}

\textbf{Explanatory variable.} In the regressions for Fig.~\ref{fig:Figure1}a-b, $T_{it}$ equals one if faculty member $i$ is senior (associate or full professor) in calendar year $t$ and zero if the faculty member is junior (assistant professor). In the other baseline regressions, the tenure indicator equals one in the tenure year and the following three years (years 0 to 3) and zero in the three preceding years (years $-3$ to $-1$). In the regressions for Fig.~\ref{fig:Figure2}d-e, we determine each faculty member's tenure status in the year disclosure $d$ was filed.

\textbf{Fixed effects.} The regressions for Fig.~\ref{fig:Figure1}a-b include calendar-year fixed effects $\gamma_t$, university fixed effects $\eta_u$ and field fixed effects $\phi_f$. All other regressions include faculty fixed effects $\alpha_i$, which account for time-invariant differences across faculty members.

\textbf{Samples.} The regressions for Fig.~\ref{fig:Figure1}a-b cover 93,009 faculty-years for 14,159 faculty members. Each faculty-year enters once for each distinct field in which the faculty member was listed between 2011 and 2020, yielding 154,037 observations. The regressions for Figs.~\ref{fig:Figure1}c-d and~\ref{fig:Figure2}a-b include 2,103 faculty members, each with one observation in each of the seven years around tenure. The regressions for Fig.~\ref{fig:Figure2}d-e include the 516 faculty members who received tenure between 2012 and 2017 and filed at least one disclosure during the seven-year window (\ref{si:licensing}). Each shared disclosure enters once for each of these faculty members listed on it, yielding 2,537 faculty-disclosure pairs from 2,461 distinct disclosures.

\textbf{Specifications.} For each outcome, we estimate the following linear model by OLS
\begin{equation}
y_{it} = \beta\,T_{it} + \mu_{it} + \varepsilon_{it}
\label{eq:linear}
\end{equation}
where $\mu_{it}$ represents the fixed effects described above and $\varepsilon_{it}$ is the error term. For simplicity, we suppress the university and field indices. For the patenting and licensing outcomes of individual disclosures (Fig.~\ref{fig:Figure2}d-e), we replace the year index $t$ with the disclosure index $d$.

The tenure indicator compares two periods and does not show when a change takes place. For the outcomes of Figs.~\ref{fig:Figure1}c-d,~\ref{fig:Figure2}a-b, and~\ref{fig:Figure2}d-e, we therefore also estimate the following linear model by OLS
\begin{equation}
y_{it} = \sum_{k \neq -1} \beta_k\,T^{k}_{it} + \alpha_i + \varepsilon_{it}
\label{eq:years}
\end{equation}
where $T^{k}_{it}$ equals one if year $t$ is $k$ years from the tenure year of faculty member $i$ and zero otherwise, for $k$ between $-3$ and 3. The year before tenure ($k = -1$) is the reference year. In the regressions for Fig.~\ref{fig:Figure2}d-e, year $t$ is the year in which disclosure $d$ was filed.

The coefficient $\beta$ measures a difference in probability for binary outcomes and a difference in mean counts for count outcomes. In the regressions for Fig.~\ref{fig:Figure1}a-b, $\beta$ measures the adjusted difference between senior and junior faculty. In those for Figs.~\ref{fig:Figure1}c-d and~\ref{fig:Figure2}a-b, $\beta$ equals the average outcome in years 0 to 3 minus the average outcome in years $-3$ to $-1$. In those for Fig.~\ref{fig:Figure2}d-e, $\beta$ measures the within-faculty difference between the two periods in the probability that a disclosure is patented or licensed. Each coefficient $\beta_k$ measures the difference between year $k$ and the year before tenure within faculty members, in the same samples.

In the regressions for Fig.~\ref{fig:Figure2}d-e, the estimate of $\beta$ rests on the 261 of the 516 faculty members who filed disclosures in both periods. We cluster standard errors at the faculty level.

\begin{figure}[H]
\centering
\includegraphics[width=0.85\columnwidth]{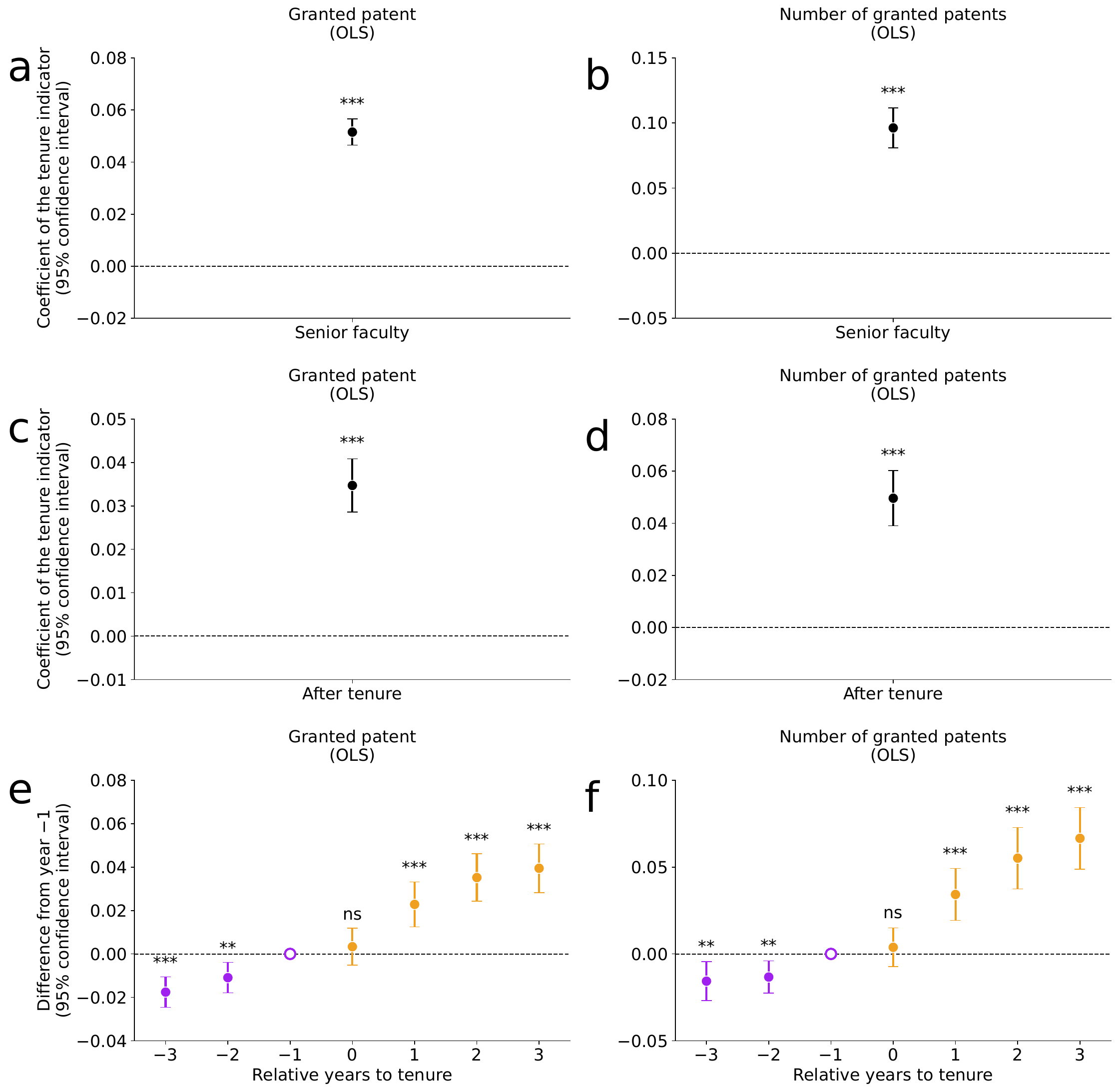}
\caption{\textbf{Linear regression estimates for patenting (Fig.~\ref{fig:Figure1}).} (\textbf{a} and \textbf{b}) Differences between senior and junior faculty in the annual probability of receiving at least one US patent (\textbf{a}) and the annual number of US patents granted (\textbf{b}), with calendar-year, university, and field fixed effects. Panels \textbf{c} to \textbf{f} show the same outcomes with faculty fixed effects. Panels \textbf{c} and \textbf{d} compare years 0 to 3 with years $-3$ to $-1$ relative to tenure. Panels \textbf{e} and \textbf{f} compare each year with the year before tenure (year $-1$, open marker). Dashed lines mark zero. Error bars show 95\% confidence intervals based on standard errors clustered at the faculty level. ***~$P<0.001$, **~$P<0.01$, *~$P<0.05$, ns~$P\geq0.05$.}
\label{fig:S_regression_linear_fig1}
\end{figure}

\begin{figure}[H]
\centering
\includegraphics[width=0.85\columnwidth]{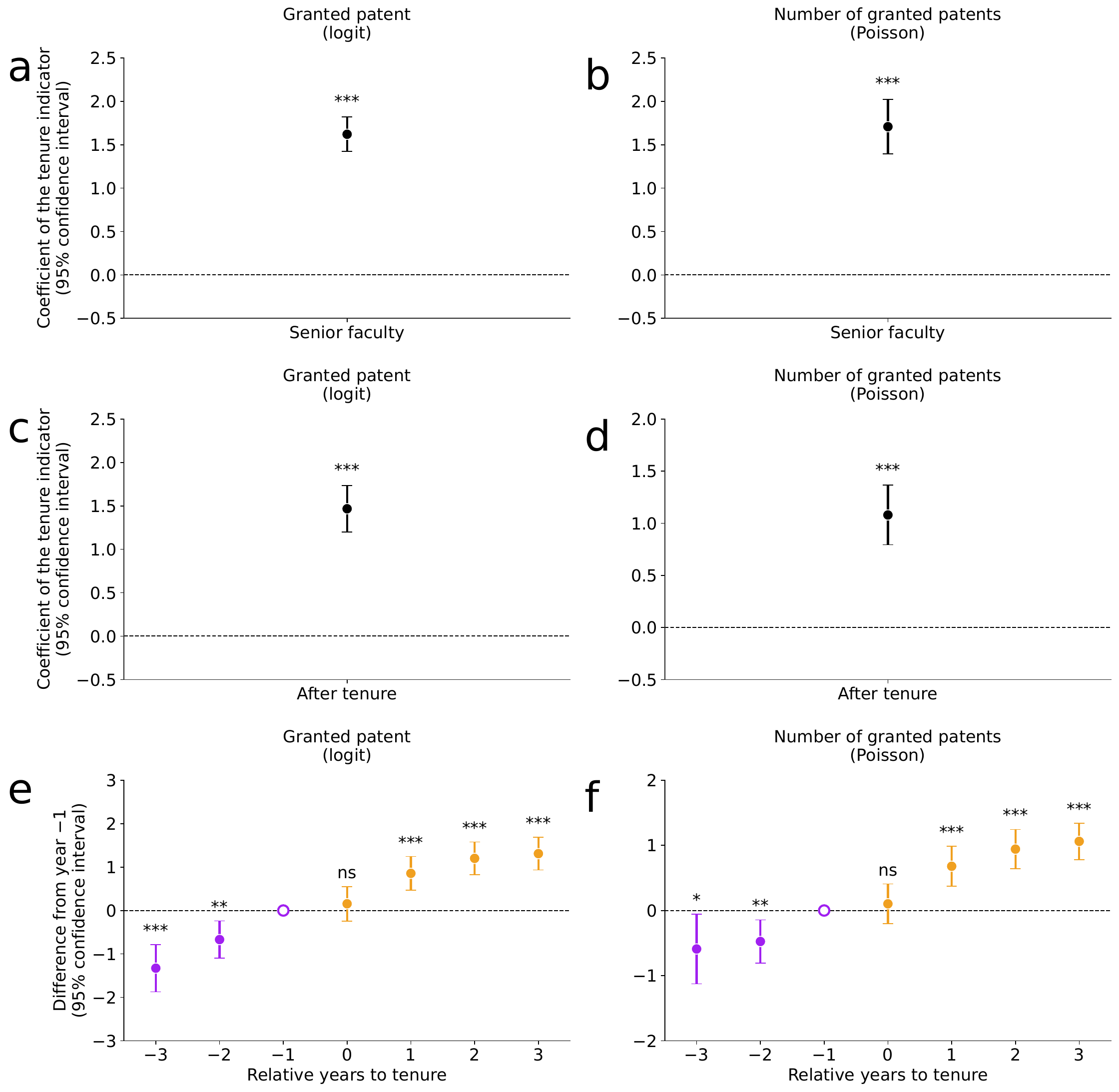}
\caption{\textbf{Logit and Poisson estimates for patenting (Fig.~\ref{fig:Figure1}).} We use the panel order of Fig.~\ref{fig:S_regression_linear_fig1} and the same fixed effects. We report log odds ratios for receiving at least one US patent in a year (\textbf{a}, \textbf{c}, \textbf{e}) and log rate ratios for the annual number of patents granted (\textbf{b}, \textbf{d}, \textbf{f}). Panels \textbf{a} and \textbf{b} compare senior with junior faculty. Panels \textbf{c} and \textbf{d} compare years 0 to 3 with years $-3$ to $-1$ relative to tenure. Panels \textbf{e} and \textbf{f} compare each year with year $-1$ (open marker). Dashed lines mark zero. Error bars show 95\% confidence intervals based on standard errors clustered at the faculty level. ***~$P<0.001$, **~$P<0.01$, *~$P<0.05$, ns~$P\geq0.05$.}
\label{fig:S_regression_fig1}
\end{figure}

\textbf{Results.} Figures~\ref{fig:S_regression_linear_fig1} and \ref{fig:S_regression_linear_fig2} show each estimated coefficient and its 95\% confidence interval, with the tenure indicator in panels a-d and the comparisons with the year before tenure in the last row. Senior faculty are more likely than junior faculty to be granted a patent and are granted more patents per year. Within faculty members, both outcomes are also higher on average in years 0 to 3 than in years $-3$ to $-1$ (\textit{P}~$<$~0.001 for all four coefficients). We find no statistically significant change within faculty members in the probability of filing a disclosure, the number of disclosures, or the probability that a disclosure leads to a granted patent or is licensed. The comparisons with the year before tenure show broadly consistent patterns at a finer resolution (Figs.~\ref{fig:S_regression_linear_fig1}e-f and~\ref{fig:S_regression_linear_fig2}e-h). All estimates are descriptive and do not identify a causal effect of tenure.

\subsection{Alternative regression models\label{si:logit}}

As a robustness check, we re-estimate the regressions in \ref{si:regressions} as logit models for binary outcomes and Poisson models for counts, with the same tenure or relative-year indicators and fixed effects (Figs.~\ref{fig:S_regression_fig1} and~\ref{fig:S_regression_fig2}). We continue to observe results broadly similar to those of the linear regressions.

\subsection{Granted patents in Dimensions\label{si:dimensions}}

\begin{figure}[H]
\centering
\includegraphics[width=0.85\columnwidth]{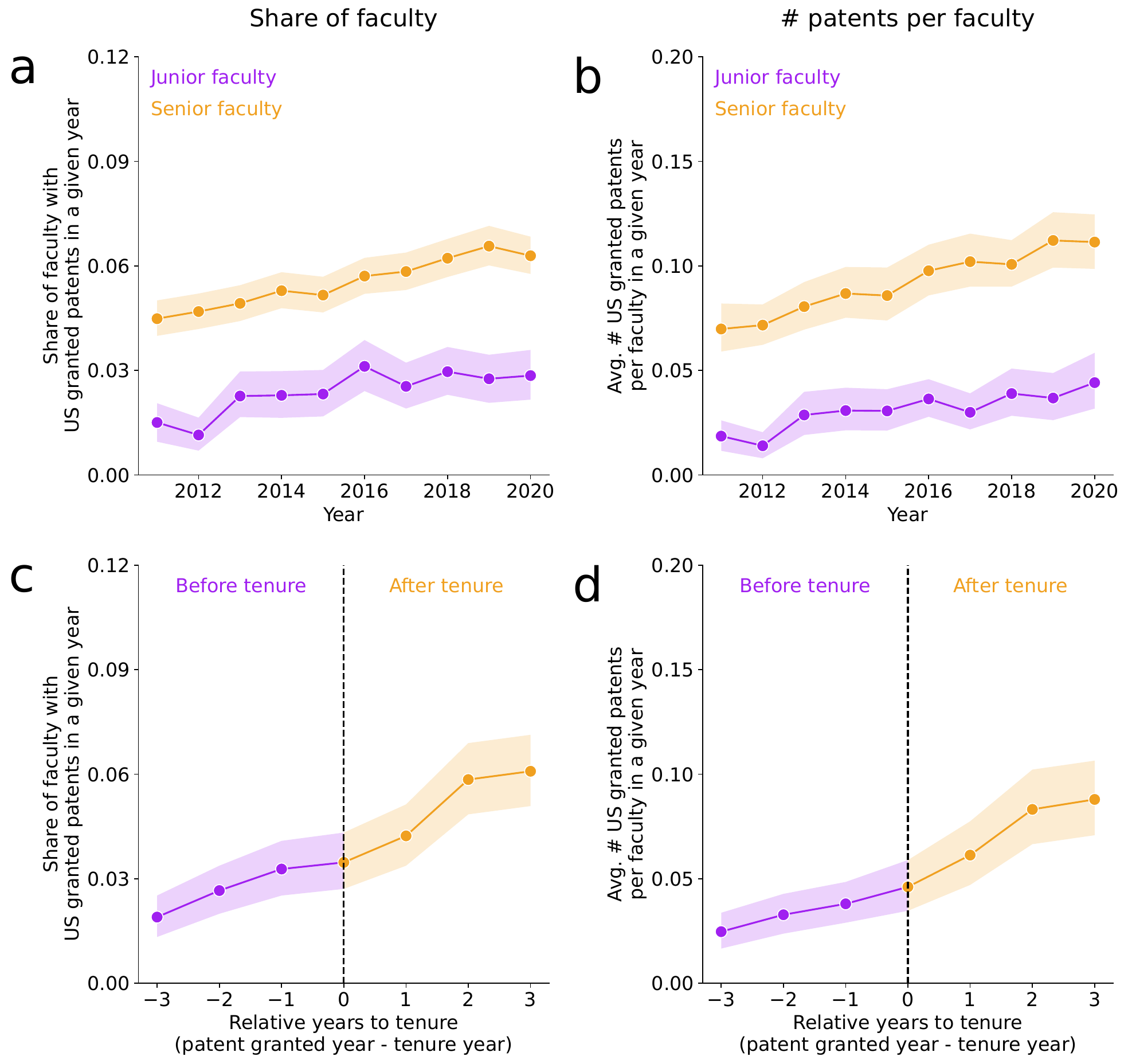}
\caption{\textbf{Granted patents in Dimensions.} We repeat the analysis in Fig.~\ref{fig:Figure1} using all US patents that Dimensions links to each faculty member, including patents assigned to other institutions. (\textbf{a} and \textbf{b}) Share of faculty granted at least one patent (\textbf{a}) and average number of patents granted per faculty member (\textbf{b}) in each calendar year, for junior and senior faculty. (\textbf{c} and \textbf{d}) The same measures by grant year relative to tenure. In \textbf{c} and \textbf{d}, the dashed line marks the tenure year. Shaded bands show 95\% bootstrap confidence intervals.}
\label{fig:S_patents_dimensions}
\end{figure}

The granted patents in Fig.~\ref{fig:Figure1} come from the TTO records, which exclude patents on inventions disclosed outside the 15 Bridge universities, such as patents from work at an earlier employer. To assess whether this affects our findings, we repeat the analyses of Fig.~\ref{fig:Figure1} using all US granted patents that the Dimensions database links to a faculty member, including patents assigned to other institutions (Fig.~\ref{fig:S_patents_dimensions}). The patterns of Fig.~\ref{fig:Figure1} are robust to this alternative source of patent data.

\subsection{Tenure cohorts\label{si:cohorts}}

\begin{figure}[H]
\centering
\includegraphics[width=0.85\columnwidth]{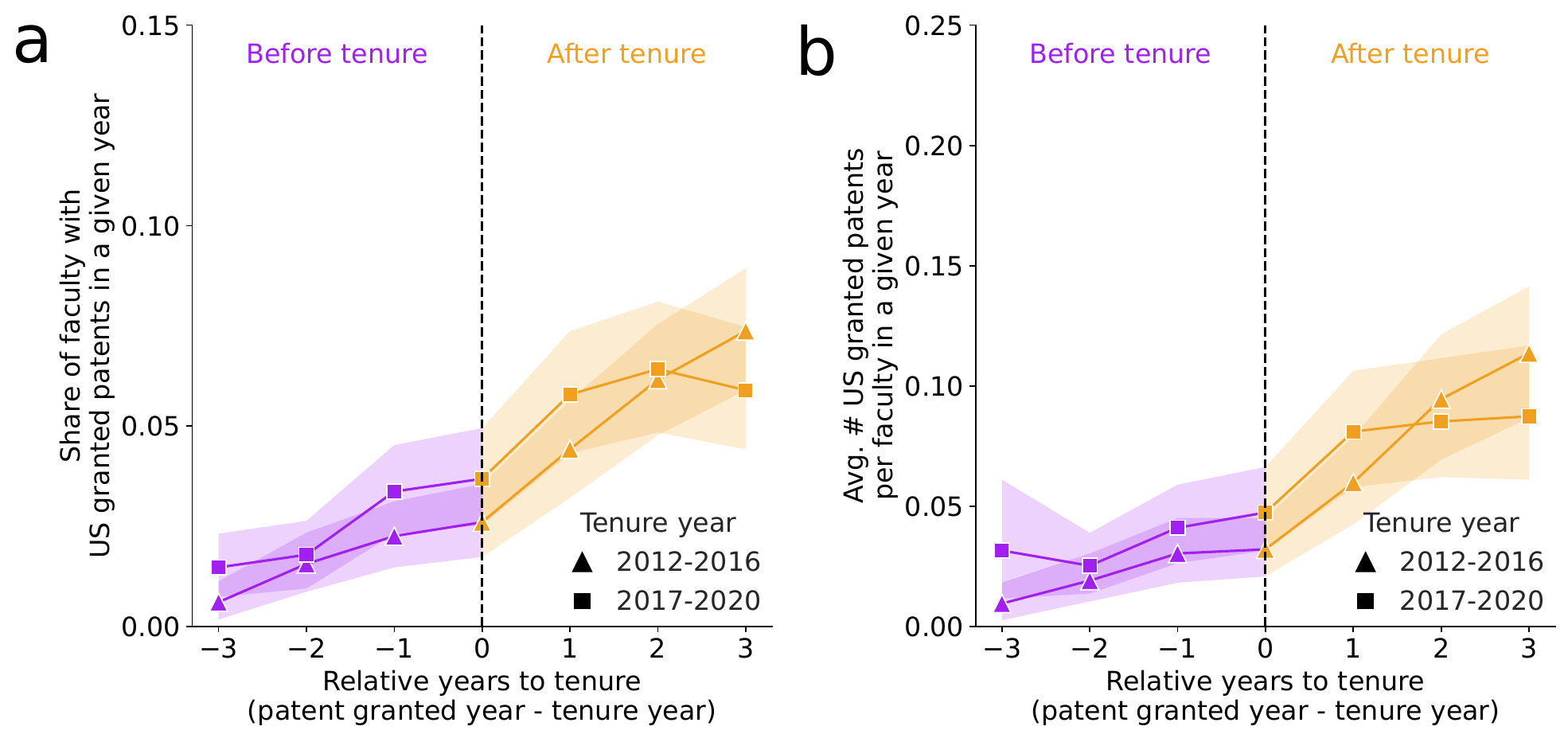}
\caption{\textbf{Granted patents by tenure cohort.} (\textbf{a}) Share of faculty granted at least one US patent in each year relative to tenure. (\textbf{b}) Average number of US patents granted per faculty member in each year. Patents come from the TTO records, as in Fig.~\ref{fig:Figure1}c-d. Triangles denote faculty who received tenure in 2012-2016 and squares those who received tenure in 2017-2020. The dashed line marks the tenure year. Shaded bands show 95\% bootstrap confidence intervals.}
\label{fig:S_patents_cohort}
\end{figure}

To examine whether the patterns around tenure hold across tenure cohorts, we split the 2,103 faculty members by tenure year (2012-2016 and 2017-2020) and repeat the analyses of Figs.~\ref{fig:Figure1}c-d and~\ref{fig:Figure2}a-b for each cohort. In both cohorts, granted patents increase around tenure (Fig.~\ref{fig:S_patents_cohort}), whereas invention disclosures remain stable (Fig.~\ref{fig:S_disclosures_cohort}).

\subsection{Alternative samples\label{si:samples}}

In Figs.~\ref{fig:Figure1}c-d, \ref{fig:Figure2}a-b, and~\ref{fig:S_application_measures}a-c, we follow faculty members over a seven-year window centered on tenure and record a zero in years with no corresponding event in the TTO records. Because these records cover the 15 Bridge universities, they may not capture inventions made at other institutions. To assess how this affects our estimates, we identify the affiliation of each faculty member in each year from the AARC rosters (\ref{si:aarc}), supplemented with a newer release covering 2011-2023. Of the 14,721 faculty-years in Figs.~\ref{fig:Figure1}c-d and~\ref{fig:Figure2}a-b (2,103 faculty members~$\times$~7~years), 13,410 (91.1\%) are affiliated with a Bridge university, 240 (1.6\%) only with other institutions, 266 (1.8\%) have no roster record, and 805 (5.5\%) precede the first roster in 2011.

\needspace{20\baselineskip}
We repeat the regressions of \ref{si:regressions} and \ref{si:logit} in four samples.
\begin{itemize}
\item \textbf{Main sample.} All seven years of every faculty member.
\item \textbf{Alternative sample 1.} The main sample without the faculty-years affiliated only with other institutions.
\item \textbf{Alternative sample 2.} Alternative sample 1 without the faculty-years between 2011 and 2023 that have no roster record.
\item \textbf{Alternative sample 3.} The main sample restricted to faculty members who received tenure in 2014 or later, so that all seven years fall within the period covered by the rosters.
\end{itemize}

\begin{figure}[H]
\centering
\includegraphics[width=0.85\columnwidth]{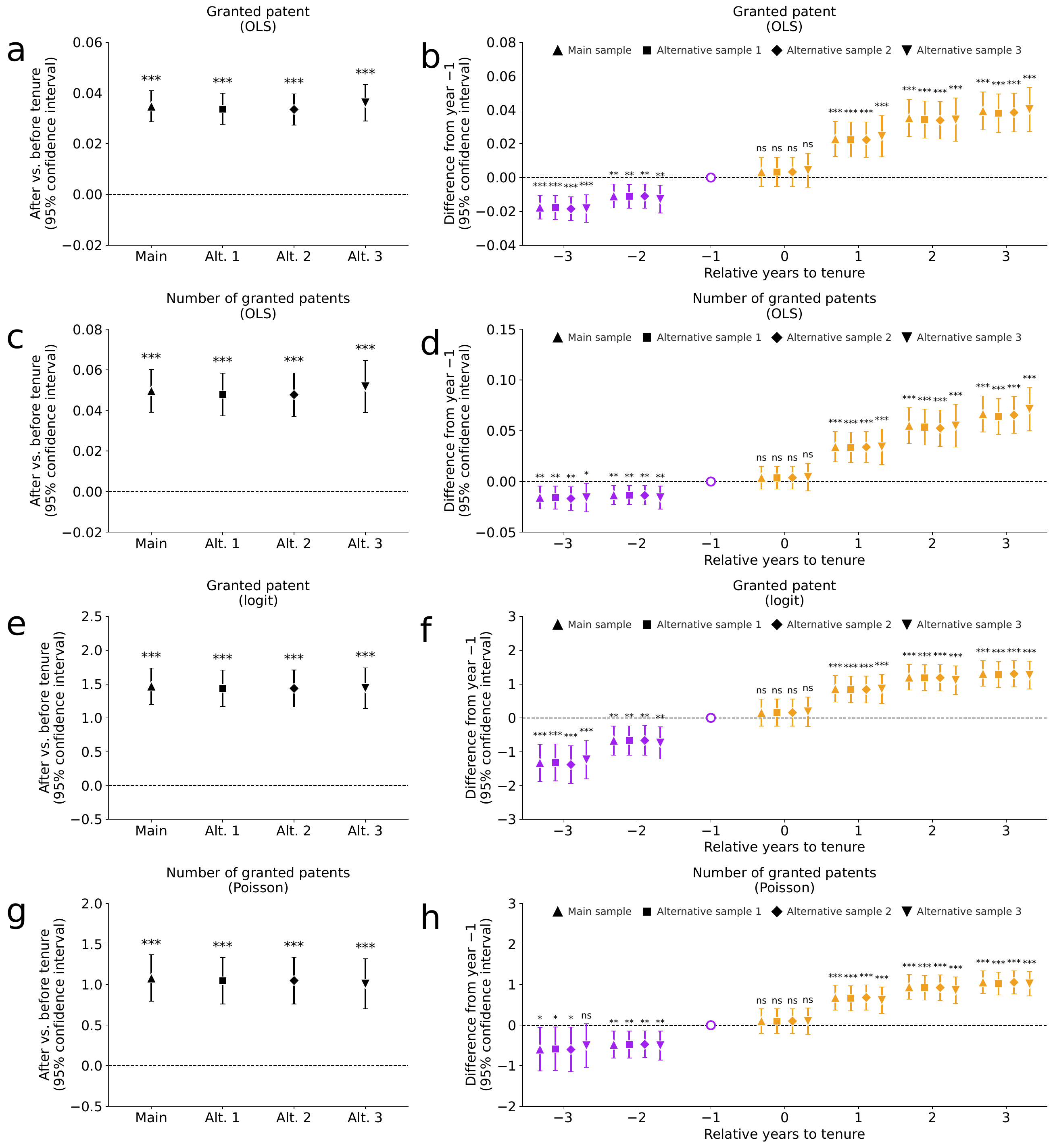}
\caption{\textbf{Patenting around tenure in alternative samples (Fig.~\ref{fig:Figure1}c-d).} Each panel compares the main and three alternative samples defined in \ref{si:samples}. All models include faculty fixed effects. For the probability of receiving at least one US patent in a year, we show linear estimates (\textbf{a}, \textbf{b}) and log odds ratios from logit models (\textbf{e}, \textbf{f}). For the annual number of patents granted, we show linear estimates (\textbf{c}, \textbf{d}) and log rate ratios from Poisson models (\textbf{g}, \textbf{h}). Left panels compare years 0 to 3 with years $-3$ to $-1$ relative to tenure. Right panels compare each year with year $-1$ (open marker). Dashed lines mark zero. Error bars show 95\% confidence intervals based on standard errors clustered at the faculty level. ***~$P<0.001$, **~$P<0.01$, *~$P<0.05$, ns~$P\geq0.05$.}
\label{fig:S_samples_patents}
\end{figure}

The results in the alternative samples closely resemble those in the main sample for both granted patents (Fig.~\ref{fig:S_samples_patents}) and invention disclosures (Fig.~\ref{fig:S_samples_disclosures}). For the patent applications in Fig.~\ref{fig:S_application_measures}a-c, the same definitions apply to faculty members who received tenure between 2012 and 2017 (\ref{si:applications}).

\subsection{Broad areas of research\label{si:areas}}

\begin{figure}[H]
\centering
\includegraphics[width=0.85\columnwidth]{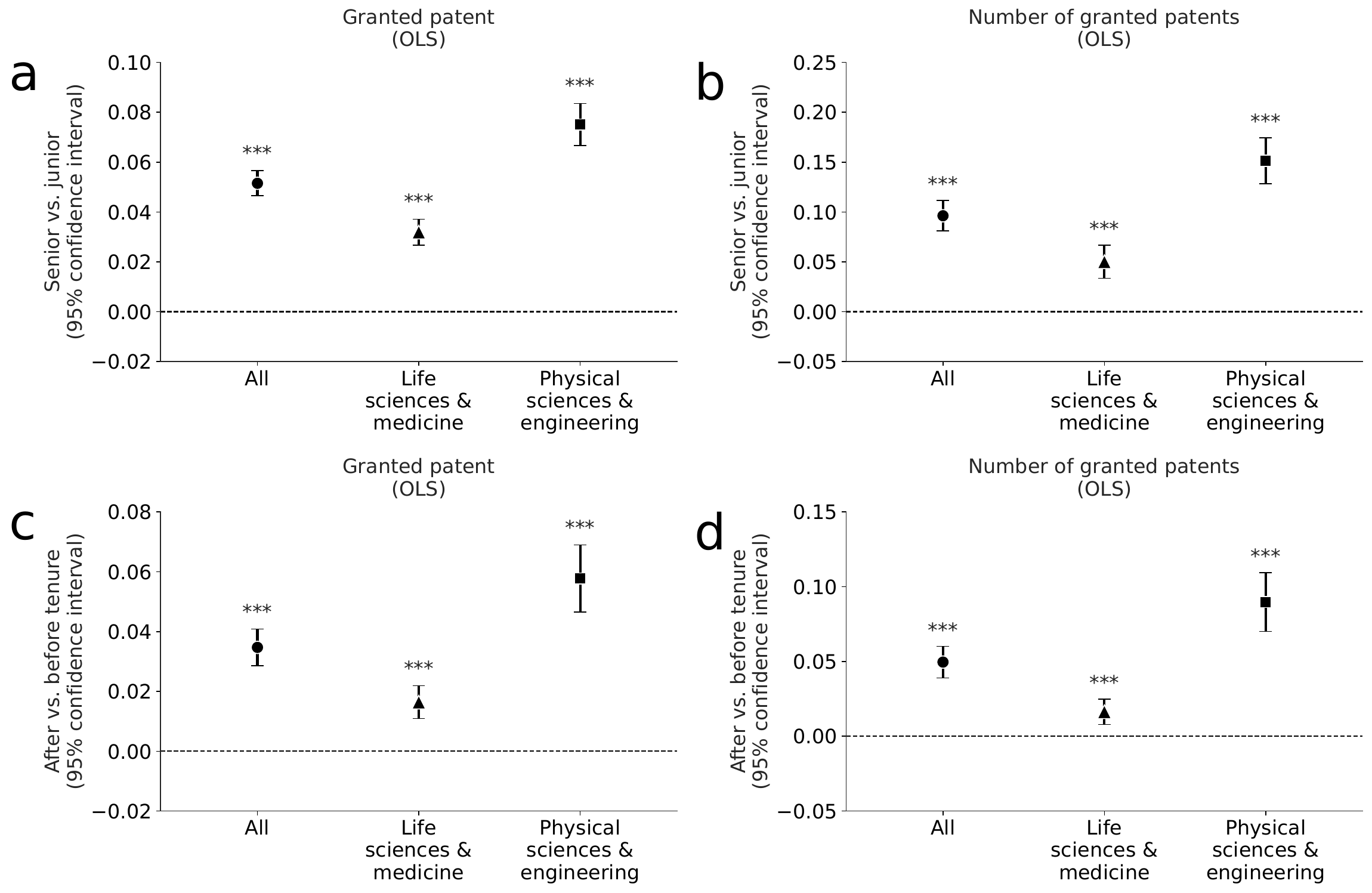}
\caption{\textbf{Patenting by broad area of research (Fig.~\ref{fig:Figure1}).} We estimate linear models for all faculty and for each research area (\ref{si:areas}). Faculty with fields in both areas enter both groups. (\textbf{a} and \textbf{b}) Differences between senior and junior faculty in the annual probability of receiving at least one US patent (\textbf{a}) and the annual number of patents granted (\textbf{b}), with calendar-year, university, and field fixed effects. (\textbf{c} and \textbf{d}) For the same outcomes, models with faculty fixed effects compare years 0 to 3 with years $-3$ to $-1$ relative to tenure. Dashed lines mark zero. Error bars show 95\% confidence intervals based on standard errors clustered at the faculty level. ***~$P<0.001$, **~$P<0.01$, *~$P<0.05$, ns~$P\geq0.05$.}
\label{fig:S_areas_patents}
\end{figure}

\begin{figure}[H]
\centering
\includegraphics[width=0.85\columnwidth]{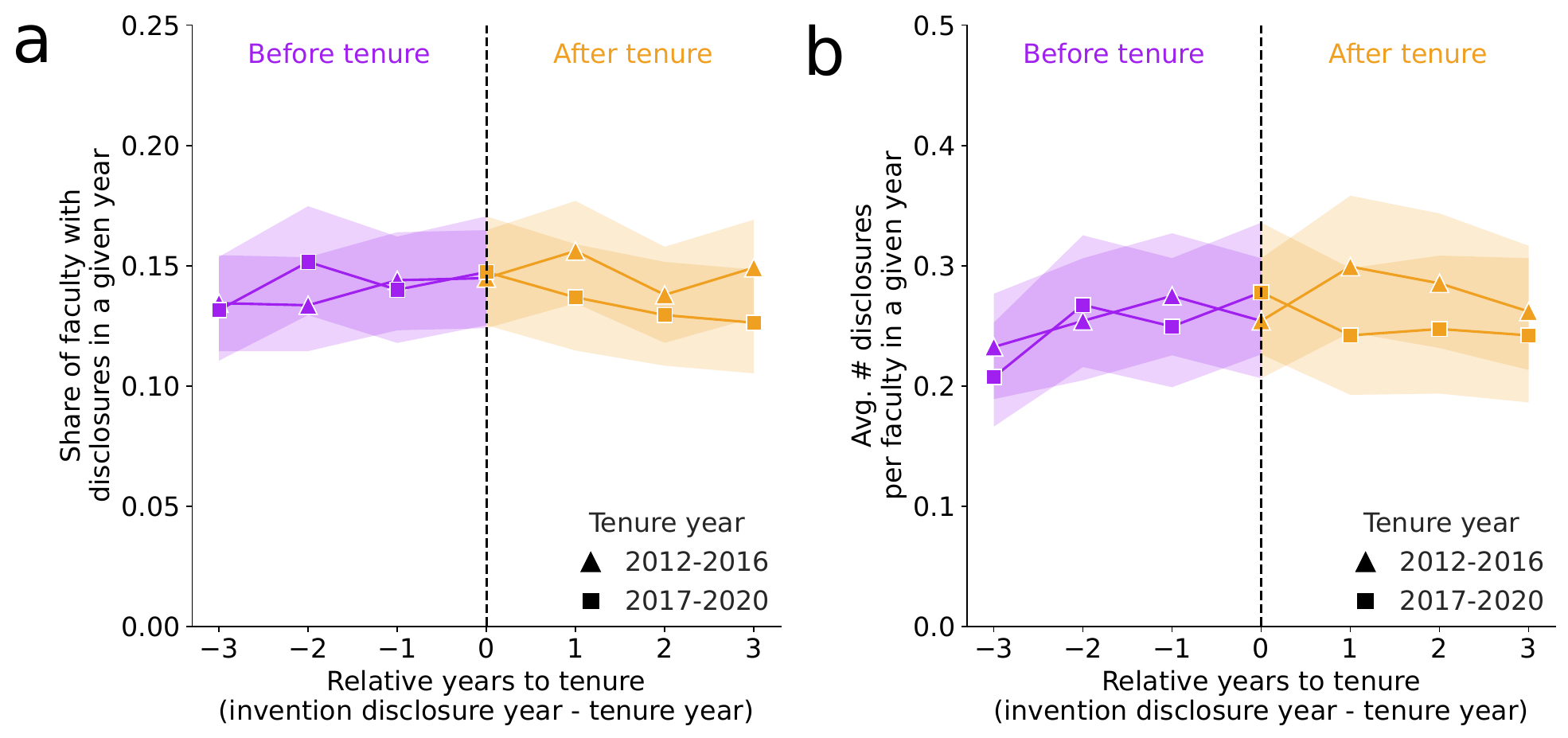}
\caption{\textbf{Invention disclosures by tenure cohort.} (\textbf{a}) Share of faculty filing at least one invention disclosure in each year relative to tenure. (\textbf{b}) Average number of disclosures per faculty member in each year. Triangles denote faculty who received tenure in 2012-2016 and squares those who received tenure in 2017-2020. The dashed line marks the tenure year. Shaded bands show 95\% bootstrap confidence intervals.}
\label{fig:S_disclosures_cohort}
\end{figure}

\begin{figure}[H]
\centering
\includegraphics[width=0.85\columnwidth]{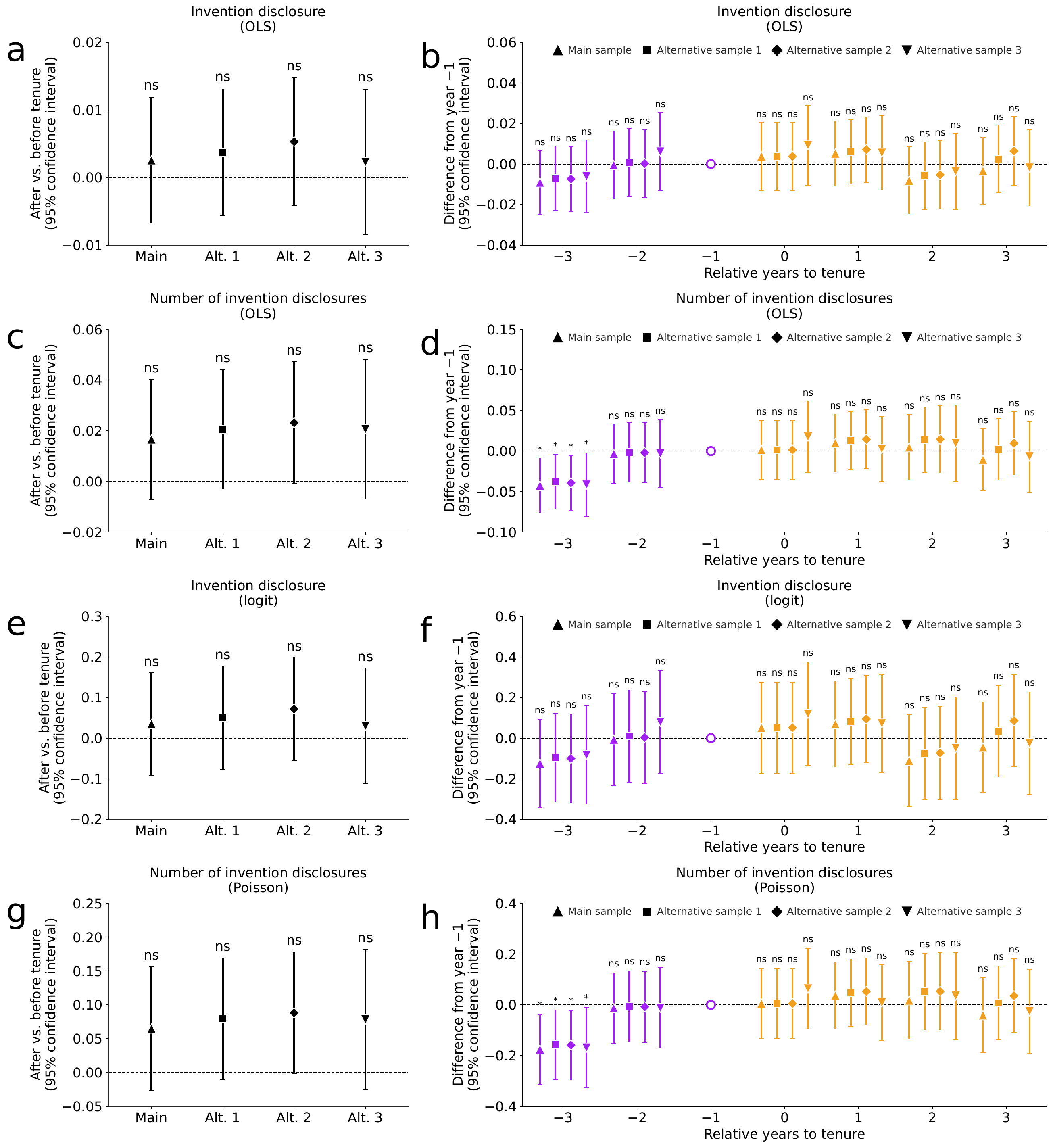}
\caption{\textbf{Invention disclosures around tenure in alternative samples (Fig.~\ref{fig:Figure2}a-b).} Each panel compares the main and three alternative samples defined in \ref{si:samples}. All models include faculty fixed effects. For the probability of filing at least one disclosure in a year, we show linear estimates (\textbf{a}, \textbf{b}) and log odds ratios from logit models (\textbf{e}, \textbf{f}). For the annual number of disclosures, we show linear estimates (\textbf{c}, \textbf{d}) and log rate ratios from Poisson models (\textbf{g}, \textbf{h}). Left panels compare years 0 to 3 with years $-3$ to $-1$ relative to tenure. Right panels compare each year with year $-1$ (open marker). Dashed lines mark zero. Error bars show 95\% confidence intervals based on standard errors clustered at the faculty level. ***~$P<0.001$, **~$P<0.01$, *~$P<0.05$, ns~$P\geq0.05$.}
\label{fig:S_samples_disclosures}
\end{figure}

\begin{figure}[H]
\centering
\includegraphics[width=0.85\columnwidth]{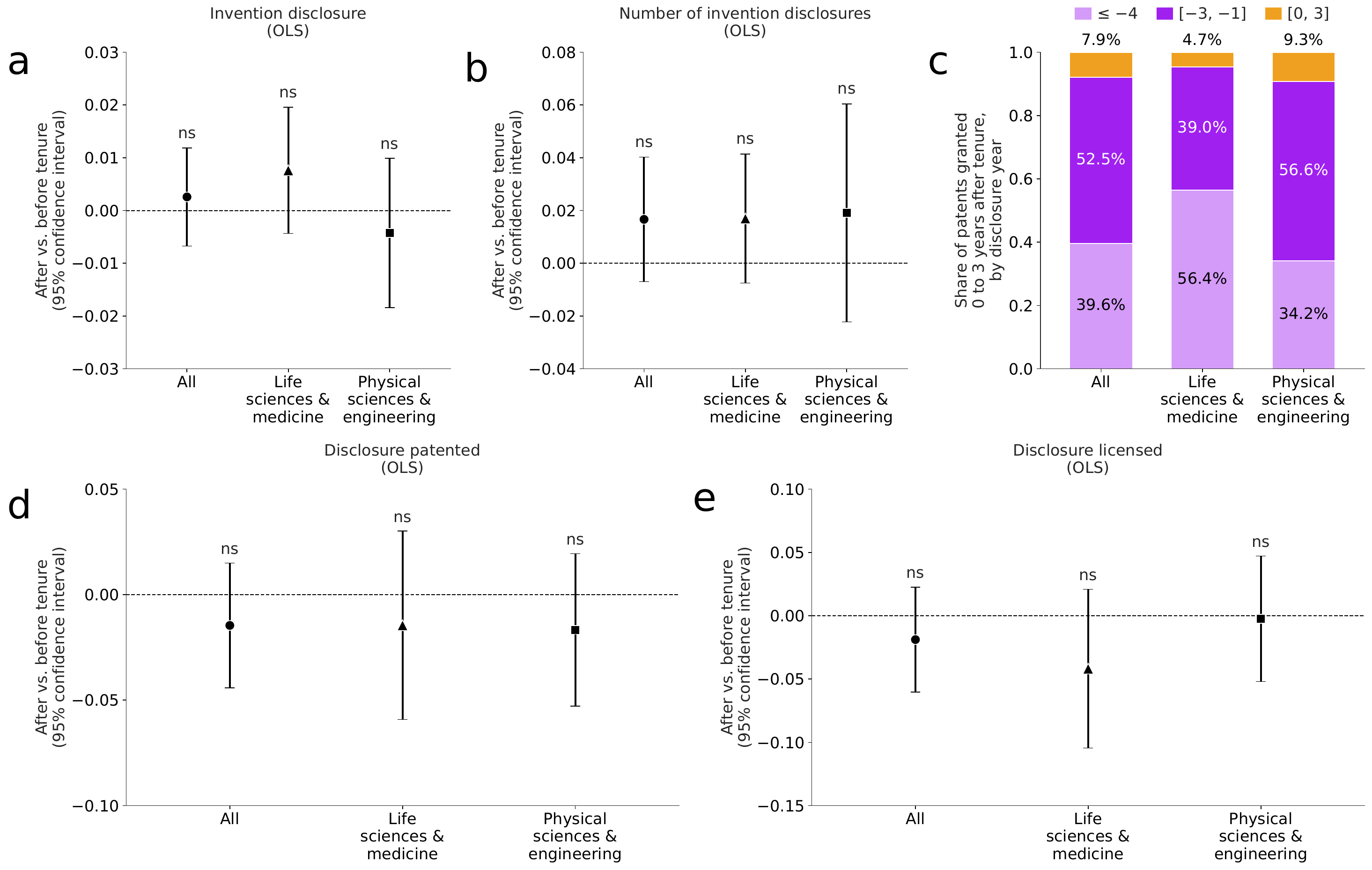}
\caption{\textbf{Invention disclosures and their outcomes by broad area of research (Fig.~\ref{fig:Figure2}).} Faculty with fields in both areas enter both groups (\ref{si:areas}). (\textbf{a} and \textbf{b}) Annual probability of filing at least one disclosure (\textbf{a}) and annual number of disclosures (\textbf{b}). (\textbf{c}) Distribution of faculty-patent pairs for US patents granted in years 0 to 3, by disclosure year relative to tenure. (\textbf{d} and \textbf{e}) Probability that a disclosure leads to a granted US patent (\textbf{d}) or a license (\textbf{e}) within four years. In \textbf{a}-\textbf{b} and \textbf{d}-\textbf{e}, linear models with faculty fixed effects compare years 0 to 3 with years $-3$ to $-1$. Dashed lines mark zero. Error bars show 95\% confidence intervals based on standard errors clustered at the faculty level. ***~$P<0.001$, **~$P<0.01$, *~$P<0.05$, ns~$P\geq0.05$.}
\label{fig:S_areas_disclosures}
\end{figure}

To examine whether our main findings hold across broad areas of research, we repeat the analyses of Figs.~\ref{fig:Figure1} and~\ref{fig:Figure2} separately for life sciences \& medicine and physical sciences \& engineering (\ref{si:aarc}). In both areas, the patterns are consistent with our main results (Figs.~\ref{fig:S_areas_patents} and~\ref{fig:S_areas_disclosures}).

\subsection{Origin of patents granted after tenure\label{si:origin}}

For Fig.~\ref{fig:Figure2}c, we trace the US patents granted to the 2,103 faculty members in the tenure year or the three subsequent years back to their underlying invention disclosures. The invention was disclosed four or more years before tenure in 249 of the 629 pairs of faculty member and patent (39.6\%), one to three years before tenure in 330 pairs (52.5\%), and from the tenure year onward in 50 pairs (7.9\%). In total, 92.1\% of the pairs originate from inventions disclosed before tenure, and the median time from disclosure to grant is five years.

\subsection{Patent applications\label{si:applications}}

We use US non-provisional patent applications from the TTO records and measure them in three ways, (i) all patent applications by filing year, (ii) the first patent application filed for each invention disclosure by filing year, and (iii) the patent application selected in (ii), dated by its priority year. For international patent applications that enter the US national stage under the Patent Cooperation Treaty (PCT), the filing year in (i) and (ii) is the year of the international filing rather than the year of entry into the United States. The priority year in (iii) is the year of the earliest filing to which the patent application claims priority, including any provisional filing. To ensure consistency across universities, we match the patent applications to Dimensions (\ref{si:dimensionsdata}) and use it as our primary source of filing and priority dates. For unmatched patent applications or missing dates, we use the TTO records. When neither source provides a priority date, we use the earliest filing date for the same invention as a proxy.

We compare these measures for the 1,365 faculty members who received tenure between 2012 and 2017. Compared with granted patents (Fig.~\ref{fig:Figure1}c), the increase around tenure is smaller for all patent applications by filing year and smaller still for first patent applications (Fig.~\ref{fig:S_application_measures}a-b). By priority year, the average share of faculty with a first patent application is similar before tenure and from the tenure year onward (Fig.~\ref{fig:S_application_measures}c). In regressions with faculty fixed effects (\ref{si:regressions}), the average increase from the tenure year onward is statistically significant by filing year but not by priority year, both in the main sample and in the alternative samples of \ref{si:samples} (Fig.~\ref{fig:S_samples_applications}). For the disclosures of Fig.~\ref{fig:Figure2}d, the share that led to a patent application within four years is similar before tenure and from the tenure year onward (Fig.~\ref{fig:S_application_measures}d).

\subsection{Granted patents and licensing\label{si:licensing}}

For Fig.~\ref{fig:Figure2}d-e, we follow the invention disclosures of the 1,365 faculty members who received tenure between 2012 and 2017 (\ref{si:applications}). For each disclosure filed in the seven-year window around tenure, we examine whether at least one US patent filed on it was granted, and whether at least one licensing agreement covering it is dated, in the calendar year of the disclosure or in one of the four subsequent years. These disclosures were all filed by 2020, and we use granted patents and licensing agreements through 2024, so that every disclosure is followed for the same period.

For the difference in licensing reported in the main text, we compare the share of disclosures licensed among those filed in the three years before tenure and among those filed from the tenure year onward. A disclosure shared by several of these faculty members counts once in each relative year. The 95\% confidence interval comes from a bootstrap with 5,000 resamples, in which we draw faculty members with replacement and keep all disclosures of each faculty member drawn, because the outcomes of one person's disclosures may be related.

\begin{figure}[H]
\centering
\includegraphics[width=0.85\columnwidth]{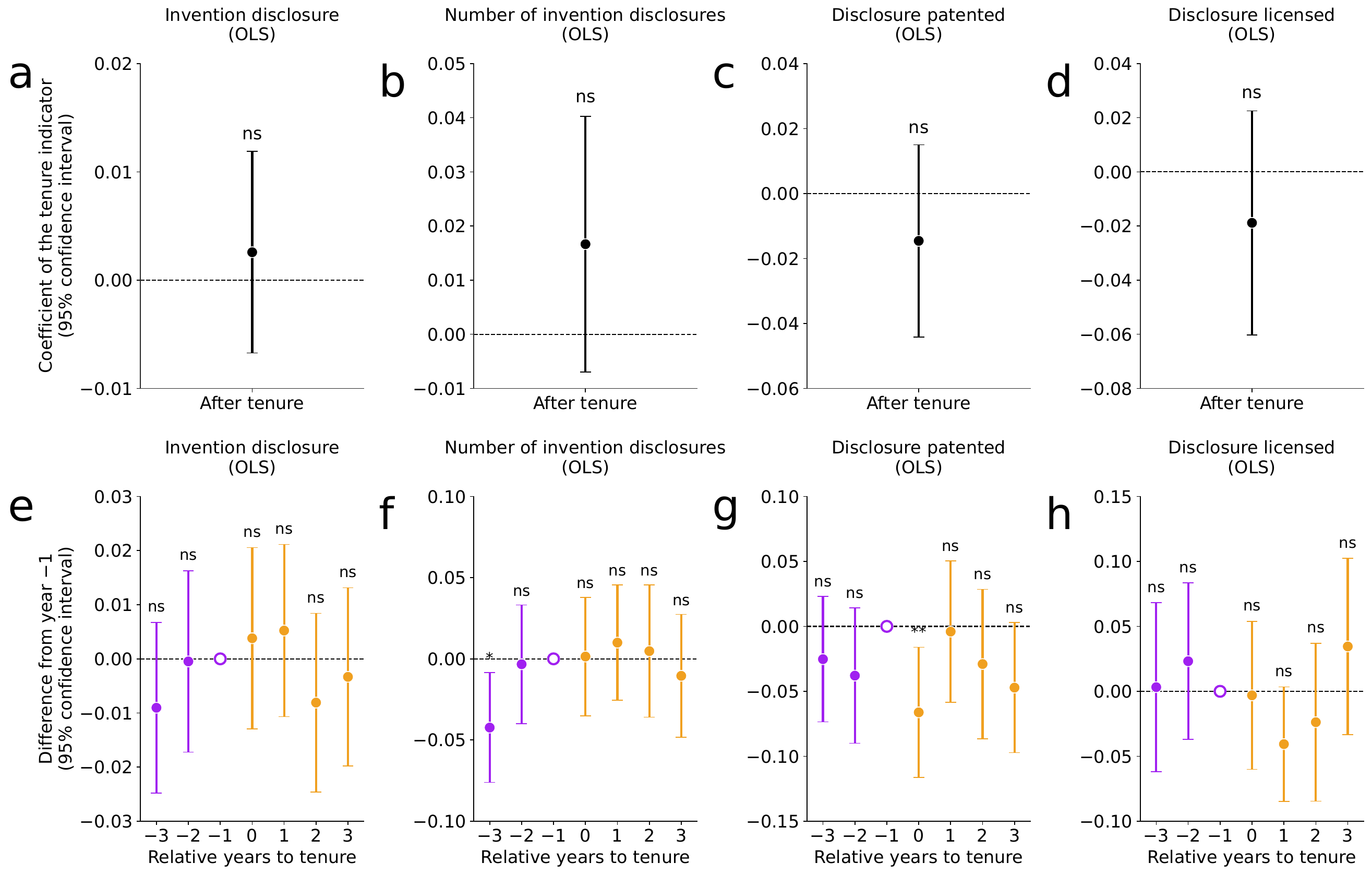}
\caption{\textbf{Linear regression estimates for invention disclosures and their outcomes (Fig.~\ref{fig:Figure2}a-b, d-e).} (\textbf{a} to \textbf{d}) Estimates compare years 0 to 3 with years $-3$ to $-1$ relative to tenure. Outcomes are the annual probability of filing at least one disclosure (\textbf{a}), the annual number of disclosures (\textbf{b}), and the probability that a disclosure leads to a granted US patent (\textbf{c}) or a license (\textbf{d}) within four years. (\textbf{e} to \textbf{h}) The same outcomes in the same order, comparing each year with year $-1$ (open marker). All models include faculty fixed effects. Dashed lines mark zero. Error bars show 95\% confidence intervals based on standard errors clustered at the faculty level. ***~$P<0.001$, **~$P<0.01$, *~$P<0.05$, ns~$P\geq0.05$.}
\label{fig:S_regression_linear_fig2}
\end{figure}

\begin{figure}[H]
\centering
\includegraphics[width=0.85\columnwidth]{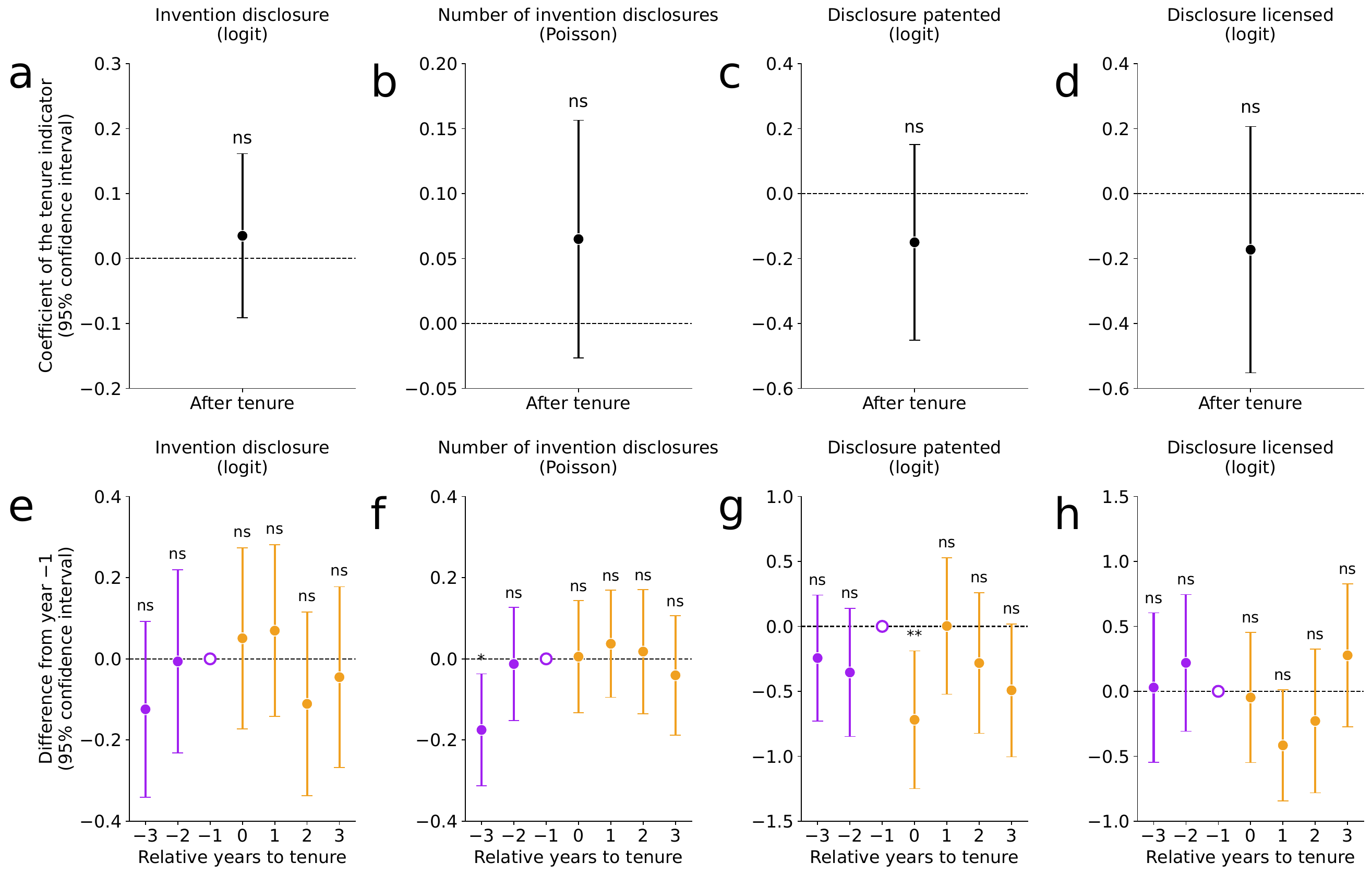}
\caption{\textbf{Logit and Poisson estimates for invention disclosures and their outcomes.} We use the same panel order and faculty fixed effects as in Fig.~\ref{fig:S_regression_linear_fig2}. Logit models show log odds ratios for filing a disclosure (\textbf{a}, \textbf{e}) and for a disclosure leading to a granted US patent (\textbf{c}, \textbf{g}) or a license (\textbf{d}, \textbf{h}) within four years. Poisson models show log rate ratios for the annual number of disclosures (\textbf{b}, \textbf{f}). Panels \textbf{a} to \textbf{d} compare years 0 to 3 with years $-3$ to $-1$ relative to tenure. Panels \textbf{e} to \textbf{h} compare each year with year $-1$ (open marker). Dashed lines mark zero. Error bars show 95\% confidence intervals based on standard errors clustered at the faculty level. ***~$P<0.001$, **~$P<0.01$, *~$P<0.05$, ns~$P\geq0.05$.}
\label{fig:S_regression_fig2}
\end{figure}

\begin{figure}[H]
\centering
\includegraphics[width=0.85\columnwidth]{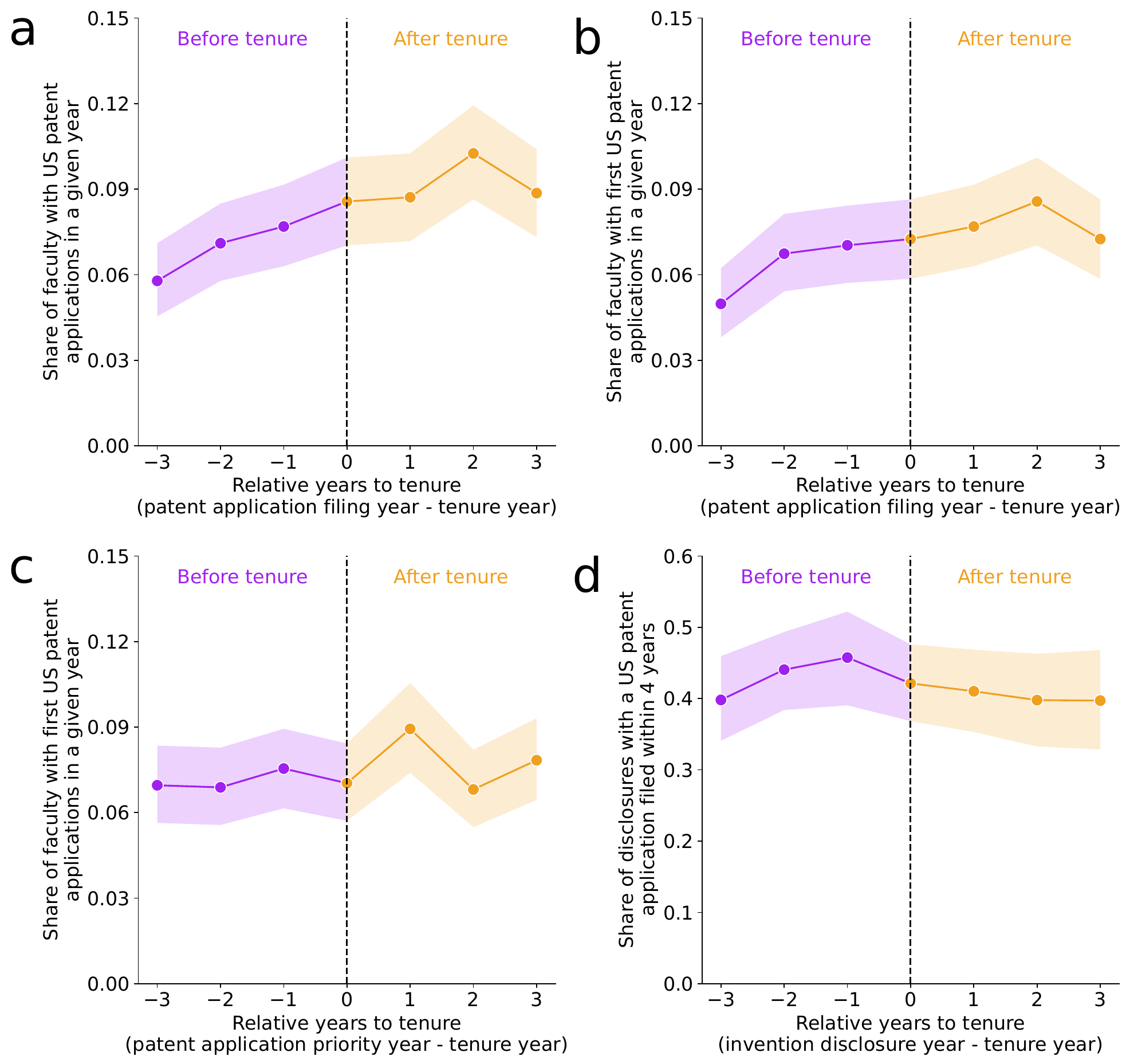}
\caption{\textbf{Patent applications around tenure.} We follow faculty who received tenure in 2012-2017 (\ref{si:applications}). (\textbf{a} to \textbf{c}) Share of faculty with at least one US non-provisional patent application in each year relative to tenure. We date all patent applications by filing year (\textbf{a}) and the first patent application for each invention by filing year (\textbf{b}) or priority year (\textbf{c}). (\textbf{d}) Share of disclosures filed in each relative year that led to a US non-provisional patent application in the disclosure year or the next four years. The dashed line marks the tenure year. Shaded bands show 95\% bootstrap confidence intervals.}
\label{fig:S_application_measures}
\end{figure}

\begin{figure}[H]
\centering
\includegraphics[width=0.85\columnwidth]{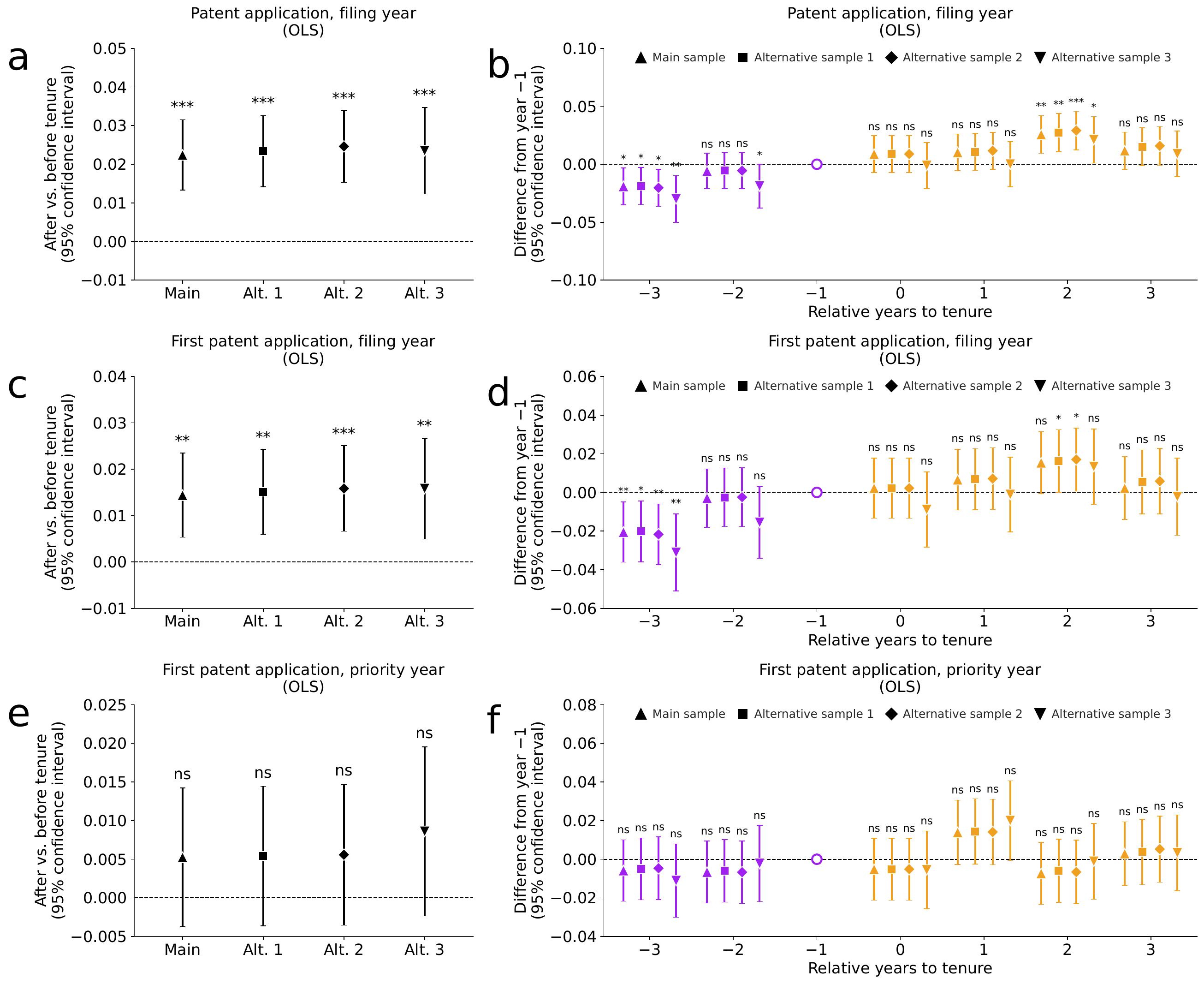}
\caption{\textbf{Patent applications around tenure in alternative samples (Fig.~\ref{fig:S_application_measures}a-c).} We apply the sample definitions in \ref{si:samples} to faculty who received tenure in 2012-2017. Linear regressions with faculty fixed effects estimate differences in the annual probability of filing a US non-provisional patent application. We date all patent applications by filing year (\textbf{a}, \textbf{b}) and the first patent application for each invention by filing year (\textbf{c}, \textbf{d}) or priority year (\textbf{e}, \textbf{f}). Left panels compare years 0 to 3 with years $-3$ to $-1$ relative to tenure. Right panels compare each year with year $-1$ (open marker). Dashed lines mark zero. Error bars show 95\% confidence intervals based on standard errors clustered at the faculty level. ***~$P<0.001$, **~$P<0.01$, *~$P<0.05$, ns~$P\geq0.05$.}
\label{fig:S_samples_applications}
\end{figure}

To examine whether these two outcomes change after tenure, we compare the disclosures that the same faculty member filed before tenure and from the tenure year onward (\ref{si:regressions}-\ref{si:logit}). In regressions with faculty fixed effects, the average change from the tenure year onward is not statistically significant for either outcome, and the comparisons with the year before tenure show broadly consistent patterns (Figs.~\ref{fig:S_areas_disclosures}-\ref{fig:S_regression_fig2}). We reach the same conclusion when we follow each disclosure for five or six years instead of four, using faculty members who received tenure between 2012 and 2016 or between 2012 and 2015, respectively. In linear regressions analogous to those in Fig.~\ref{fig:S_regression_linear_fig2}c-d, the average change from the tenure year onward is not statistically significant for granted patents ($P=0.51$ for five years and $P=0.23$ for six years) or for licensing ($P=0.98$ and $P=0.90$, respectively).

\subsection{Papers per faculty member around tenure\label{si:papers}}

\begin{figure}[H]
\centering
\includegraphics[width=0.85\columnwidth]{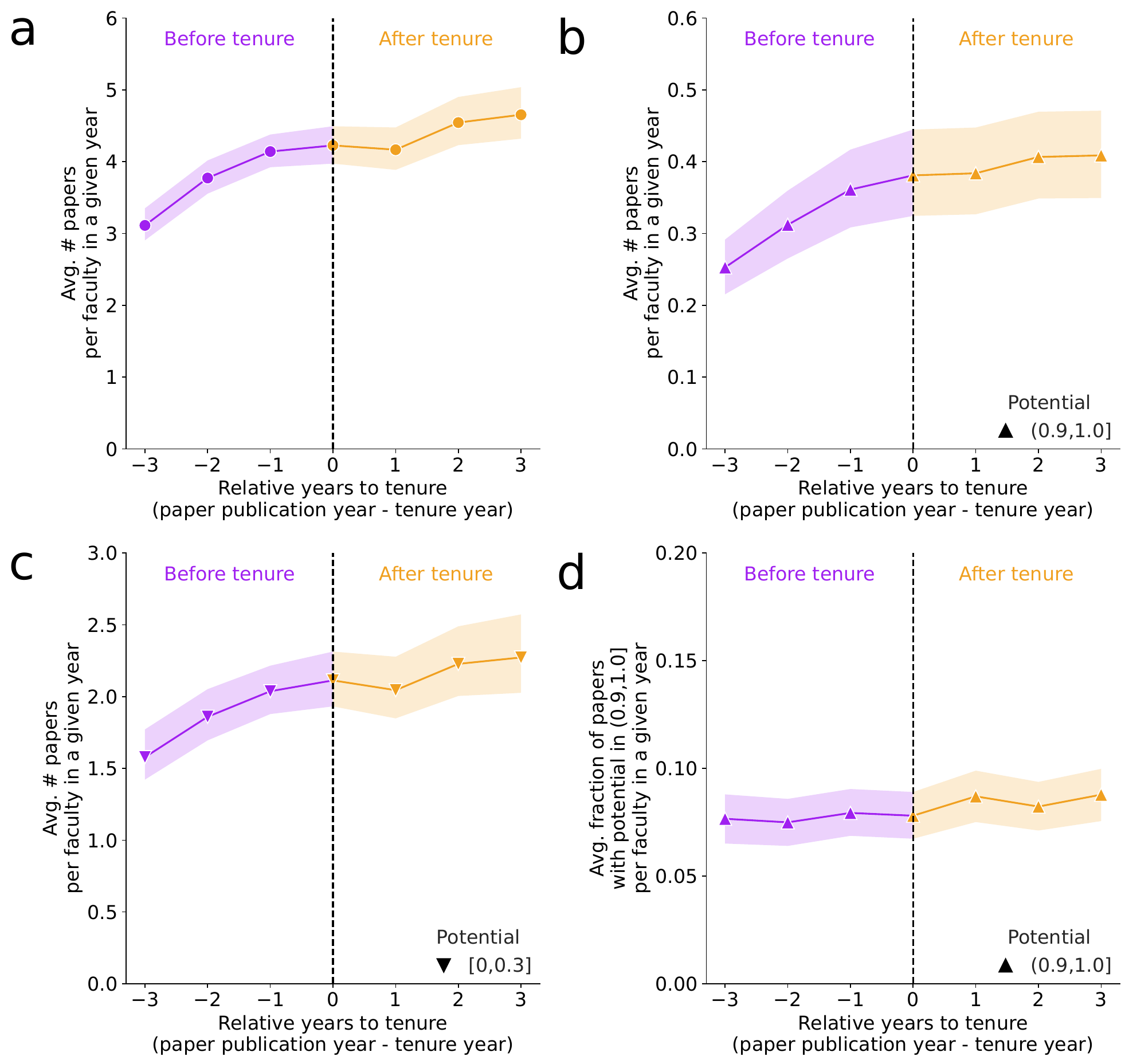}
\caption{\textbf{Publications and their estimated commercial potential around tenure.} We follow faculty who received tenure in 2012-2017 and count papers with an estimated commercial potential score (\ref{si:papers}-\ref{si:potential}). (\textbf{a} to \textbf{c}) Average annual number of papers per faculty member, including zero counts, for all scored papers (\textbf{a}), papers with scores above 0.9 (\textbf{b}), and papers with scores of 0.3 or less (\textbf{c}). (\textbf{d}) We calculate each faculty member's share of scored papers above 0.9 and average these shares over faculty with at least one scored paper that year. The dashed line marks the tenure year. Shaded bands show 95\% bootstrap confidence intervals.}
\label{fig:S_papers}
\end{figure}

To measure how much faculty members publish around tenure, we follow the 1,365 faculty members who received tenure between 2012 and 2017. Figure~\ref{fig:S_papers}a shows the average number of papers per faculty member in each year relative to tenure, where we count research articles in Dimensions. We then compare papers with the highest and the lowest estimated commercial potential (\ref{si:potential}), with scores above 0.9 and of at most 0.3 (Fig.~\ref{fig:S_papers}b-c). Both groups grow from three years before tenure to the tenure year. The share of a faculty member's own papers in the highest group is also similar in every year of the window, averaged over the faculty members with at least one paper in that year (Fig.~\ref{fig:S_papers}d).

\subsection{Estimating the commercial potential of scientific papers\label{si:potential}}

To examine whether the growth in publications before tenure extends to research with high commercial potential, we train a machine learning model that estimates the patentability of individual papers from their abstracts, building on recent work~\cite{SM:masclans2025measuring,SM:wang2024innovationinsights}. We use patentability as a proxy for commercial potential, since patents are an important route from university research to practical use and can be observed for a large number of papers.

For each publication year \textit{t}, we construct a supervised learning task with a training set, a validation set, and a test set. The training set covers papers published from \textit{t}~$-$~5 to \textit{t}~$-$~2. We treat papers that appear in patent-paper pairs (\ref{si:ros}) as positive examples, using only pairs whose patent application was filed by \textit{t}~$-$~2. We then draw an equal number of negative examples by randomly sampling papers that appear in no patent-paper pair, matched on publication year and field. We further use the papers in patent-paper pairs and their matched papers from year \textit{t}~$-$~1 as a validation set for hyperparameter tuning, and those from year \textit{t} as a test set for evaluating model performance.

We use SPECTER2, a language model designed for scientific documents, to generate a vector embedding for each paper's abstract~\cite{SM:singh2023scirepeval}. We then use these embeddings as inputs to train a separate XGBoost classifier for each publication year~\cite{SM:chen2016xgboost}. The model takes only the abstract text as input, deliberately excluding metadata such as author identities, institutional affiliations, and journal names, so that the score reflects the content of the research. The average area under the receiver operating characteristic curve (AUC) across the test sets from 2009 to 2020, the publication years in our analysis, is 0.87, indicating that the model has high predictive performance in distinguishing papers that appear in patent-paper pairs from papers that do not.

We then apply the trained model of each year to the papers that faculty members published in that year. Each paper receives a score between 0 and 1, with higher scores indicating greater estimated commercial potential. We group papers into four bands, with scores of at most 0.3, above 0.3 to 0.7, above 0.7 to 0.9, and above 0.9. We compare the highest and the lowest band (\ref{si:papers}) and use all four bands as control variables (\ref{si:controls}).

\subsection{Controlling for publication volume and commercial potential\label{si:controls}}

To examine whether the stability of inventive activity around tenure persists after accounting for changes in scientific output, we re-estimate the regressions for Fig.~\ref{fig:Figure2}a-b with controls for the number and the estimated commercial potential of the papers that each faculty member published in the same year (\ref{si:papers}-\ref{si:potential}). We use the 1,365 faculty members who received tenure between 2012 and 2017.

\begin{figure}[H]
\centering
\includegraphics[width=0.85\columnwidth]{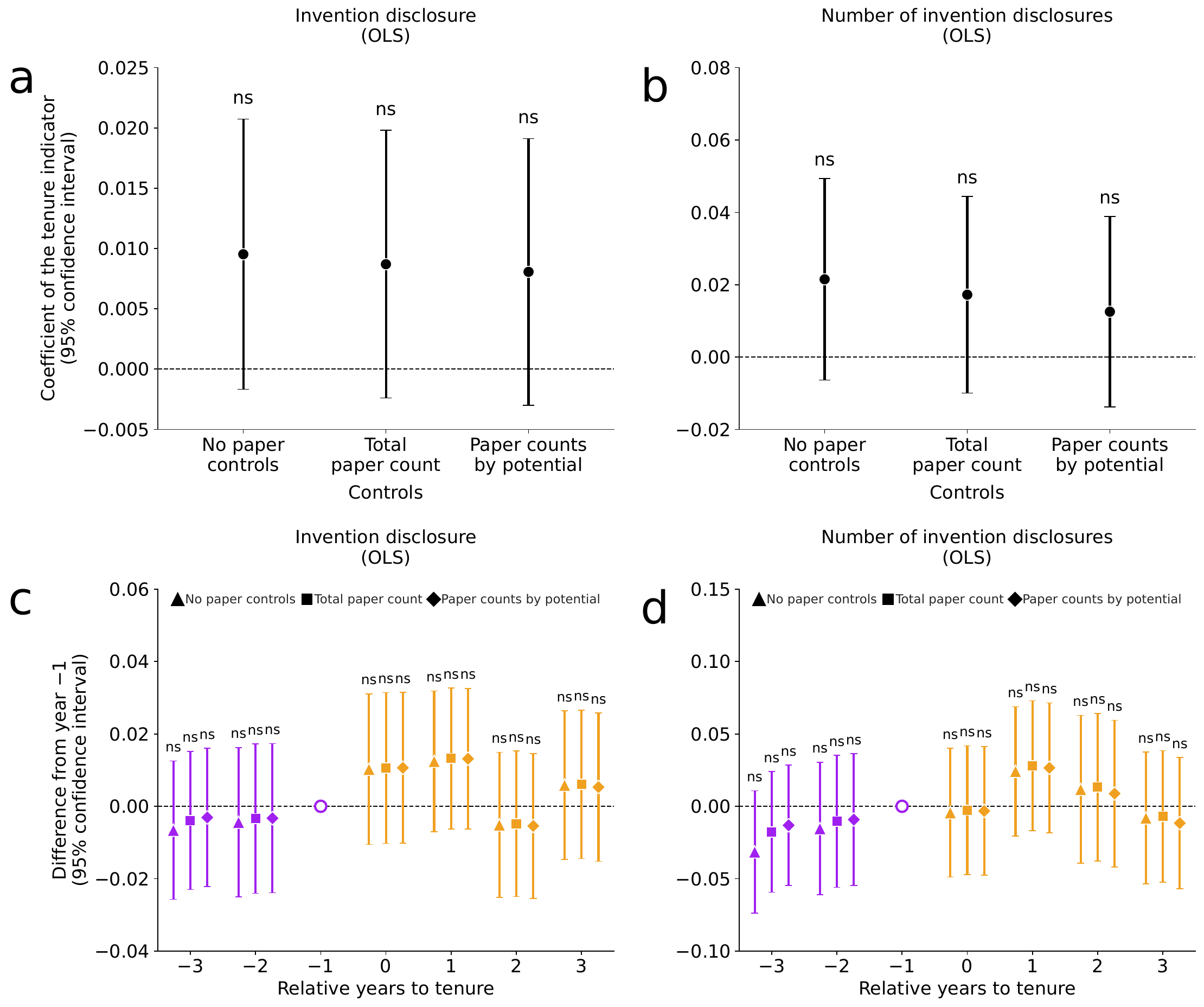}
\caption{\textbf{Invention disclosures around tenure with publication controls.} We estimate linear models with faculty fixed effects for the 2012-2017 tenure cohorts (\ref{si:controls}). (\textbf{a} and \textbf{b}) Differences in the probability of filing at least one disclosure (\textbf{a}) and the number of disclosures (\textbf{b}), comparing years 0 to 3 with years $-3$ to $-1$ relative to tenure. (\textbf{c} and \textbf{d}) The same outcomes relative to year $-1$ (open marker). Each panel shows three models, one without publication controls, one with the number of papers each faculty member published that year, and one with separate paper counts for the four bands of estimated commercial potential. Each count $n$ enters as $\log(1+n)$. Dashed lines mark zero. Error bars show 95\% confidence intervals based on standard errors clustered at the faculty level. ***~$P<0.001$, **~$P<0.01$, *~$P<0.05$, ns~$P\geq0.05$.}
\label{fig:S_regression_controls_linear}
\end{figure}

\begin{figure}[H]
\centering
\includegraphics[width=0.85\columnwidth]{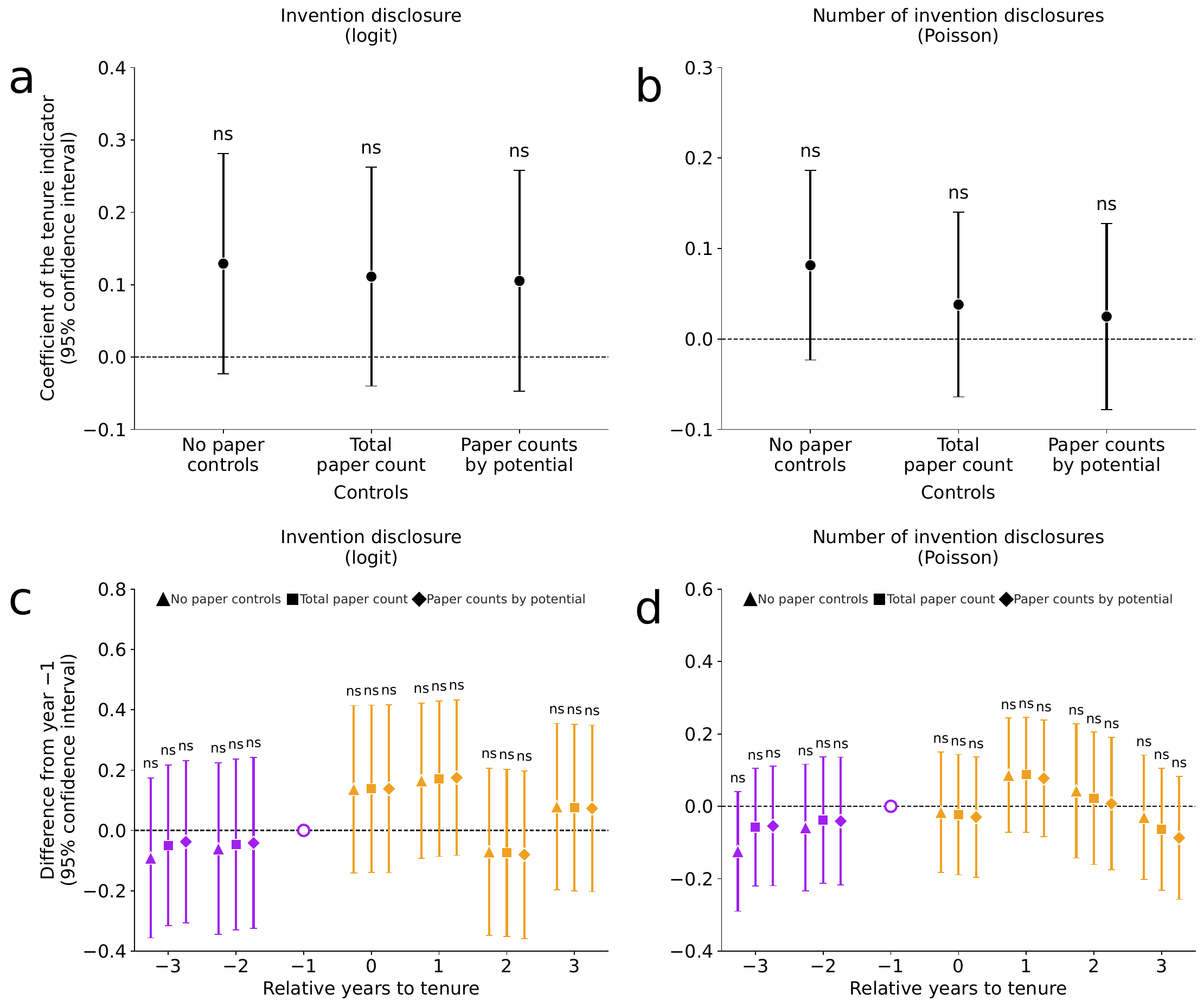}
\caption{\textbf{Logit and Poisson estimates for disclosures with publication controls.} We use the same faculty fixed effects and publication controls as in Fig.~\ref{fig:S_regression_controls_linear}. Logit models show log odds ratios for filing at least one disclosure in a year (\textbf{a}, \textbf{c}). Poisson models show log rate ratios for the annual number of disclosures (\textbf{b}, \textbf{d}). Panels \textbf{a} and \textbf{b} compare years 0 to 3 with years $-3$ to $-1$ relative to tenure. Panels \textbf{c} and \textbf{d} compare each year with year $-1$ (open marker). Dashed lines mark zero. Error bars show 95\% confidence intervals based on standard errors clustered at the faculty level. ***~$P<0.001$, **~$P<0.01$, *~$P<0.05$, ns~$P\geq0.05$.}
\label{fig:S_regression_controls}
\end{figure}

We estimate three versions of each regression, all with faculty fixed effects. The first includes no further controls, and the second controls for the number of papers that faculty member $i$ published in year $t$, using $\log(1+n_{it})$. The third replaces this variable with four variables, $\log(1+n_{itb})$, where $n_{itb}$ is the number of these papers in band $b$ of estimated commercial potential. Across all three versions, we find no statistically significant change in the probability of filing a disclosure or in the number of disclosures from the tenure year onward, and the comparisons with the year before tenure yield similar results (Fig.~\ref{fig:S_regression_controls_linear}). Logit and Poisson models lead to the same conclusion (Fig.~\ref{fig:S_regression_controls}).

\clearpage

\phantomsection

\clearpage

\phantomsection
\addcontentsline{toc}{section}{Supplementary Figures}
\section*{Supplementary Figures}

\clearpage

\clearpage

\clearpage

\clearpage

\clearpage

\clearpage

\clearpage

\clearpage

\clearpage

\clearpage

\clearpage

\clearpage

\clearpage

\clearpage

\clearpage

\end{document}